%% file: main.tex
\documentclass[preprint,10pt]{elsarticle}
\usepackage[a4paper,top=2cm,bottom=2cm,left=2cm,right=2cm,
marginparwidth=1.75cm]{geometry}
\usepackage{listings}
\usepackage{amssymb,amsmath,mathtools,amsthm,amsbsy}
\usepackage{cuted,graphicx,array}
\usepackage[format=hang]{caption}
\usepackage[rgb]{xcolor}
\usepackage{tikz,pgfplots}
\usepackage{afterpage}
\usetikzlibrary{decorations.markings}
\usetikzlibrary{calc,arrows.meta}
\newcommand{\bs}{\boldsymbol}
\pgfplotsset{compat=1.18,/pgf/number format/.cd,fixed}
\usepackage[colorlinks=true, allcolors=blue]{hyperref}
\usepackage{float}

\title{Isotropic Macroscopic Elasticity of the Penrose $P_3$ Tiling Skeletons}
\author[label1,label2]{Romain Rieger}
\affiliation[label1]{organization={Université de Lyon, Lyon, VetAgro Sup, UPSP ICE 2021},
             addressline={A104, 1 Av. Bourgelat},
             city={Marcy l'Étoile},
             postcode={69280},
             country={France}}
\affiliation[label2]{organization={Univ. Lyon, École Centrale de Lyon},%
            addressline={36 Av. Guy de Collongue},
            city={Ecully},
            postcode={69134},
            country={France}}
\author[label3]{Alexandre Danescu\corref{cor1}}
\ead{alexandre.danescu@ec-lyon.fr}
\cortext[cor1]{Corresponding author}
\affiliation[label3]{organization={Lyon Institute of Nanotechnologies, Université de Lyon, CNRS - UMR 5270, École Centrale de Lyon,\\ INSA Lyon, UCBL, CPE Lyon},
             addressline={36 Guy de Collongue},
             city={Ecully},
             postcode={69134},
             country={France}}

\begin{document}
\begin{abstract}
This paper explores the macroscopic elasticity of the Penrose $P_{3}$ tiling skeleton endowed with discrete elastic nearest-neighbour (NN) and angular interactions. We compute the anisotropy of the macroscopic elastic response for random realizations of increasing size. As expected, numerical results indicate that the macroscopic limit exists and is isotropic. In order to understand the extent of the isotropic macroscopic behavior, we note that all tilings of the $P_{3}$ class are locally indistinguishable: any finite patch of one of them occurs, with the same frequency, in every other one. This observation allows us to reduce the computation of the macroscopic response to any of the two Penrose $P_{3}$ tilings that possess a global five-fold symmetry point, namely the so-called Star and Sun configurations. For these two configurations, if the macroscopic limit exists, then it can be computed along any sequence of domains of increasing size. In particular, along the sequence of disks centered at the high-symmetry point, group representation arguments show that the result is isotropic at any disk size. We further explore the dependence of the macroscopic moduli $(\lambda, \mu)$ on the microscopic interaction stiffnesses using two types of angular interactions: the Kirkwood–Keating approximation and the pure-angular three-body interaction energy. We also determine the range of microscopic stiffnesses for which the discrete structure is stable and the macroscopic Hooke tensor is positive-definite, the stability of the structure being checked independently of the positivity of the macroscopic response. Most interestingly, our results show that for a wide range of stiffness ratios, the Penrose $P_{3}$ tiling skeleton has a negative Poisson's ratio. 
From a larger theoretical perspective, this paper paves the way to build aperiodic planar (or spatial) tilings with isotropic macroscopic behavior as projections of specific symmetric sections from higher-dimensional spaces.

\end{abstract}
\maketitle
\tableofcontents

\section{Introduction}
\input{Introduction}
\section{Penrose type tilings}
\input{Cut_and_project}
\section{Discrete elastic energy}
\input{Energy}

\subsection{Anisotropy factor}
\input{Anisotropy}
\section{Implementation and numerical results}\label{sec:implementation}
\input{Implementation}

\section{Conclusions}
\input{Conclusions}
\input{Appendix-A}
\section*{Acknowledgement}
We acknowledge helpful technical assistance from Raphael Lopez and computational resources provided by the Lyon Institute of Nanotechnology. This work was granted access to the HPC resources of PMCS2I (Pôle de Modélisation et de Calcul en Sciences de l'Ingénieur de l'Information) of the École Centrale de Lyon, Écully, France. 

\section*{Declaration of generative AI and AI-assisted technologies in the manuscript preparation process}

During the preparation of this work the authors used Claude Opus (Anthropic) to develop the Python scripts used to generate the tilings, to adapt the original computation program so that it runs on a computing cluster, and to assist with drafting, revising and reviewing the manuscript. After using this tool, the authors reviewed and edited the content as needed and take full responsibility for the content of the publication. The use of Claude for code development is described in the Implementation section.

\bibliographystyle{unsrturl}
\bibliography{penrose.bib}
\end{document}

%% file: Introduction.tex
The macroscopic response of a solid depends on both the intrinsic properties of its constituents and their spatial arrangement. Metamaterials exploit this coupling to reach effective properties that the base material alone does not exhibit. Architected cellular solids obtained by additive manufacturing \cite{Benedetti2021} owe their macroscopic behavior to their internal geometry rather than to the constituent material. For periodic cellular structures such as honeycombs, trusses or kagome networks, this geometry--property relation has been extensively studied and made quantitative by homogenization theory \cite{Gibson1997,Fleck2010,ostoja2007}. In linear elasticity, the
elastic energy of a lattice endowed with local stiffnesses
$\{k_\alpha\}$ on a geometric skeleton $\mathcal{S}$ is quadratic in the
displacements and homogeneous of degree one in the stiffnesses. As a
consequence, the effective Hooke tensor satisfies
\begin{equation}
	\mathbb{H}\bigl(\{k_\alpha\},\mathcal{S}\bigr)
	= k_1\,\mathbb{H}\bigl(\{k_\alpha/k_1\},\mathcal{S}\bigr),
	\label{eq:scaling}
\end{equation}
so that, once normalized by a reference stiffness, the macroscopic
response depends only on the dimensionless stiffness ratios and on the
geometry. This separation allows one to isolate the specific
contribution of the pattern $\mathcal{S}$ to the macroscopic behavior.
In addition, Neumann's principle requires the effective response to
inherit the symmetries of the pattern \cite{danescu1997}: for any $g$ in
the symmetry group of $\mathcal{S}$,
\begin{equation}
	g \star \mathbb{H} = \mathbb{H},
	\label{eq:neumann}
\end{equation}
where $g\,\star$ denotes the natural action of the orthogonal group on
fourth-order tensors\footnote{In components, $(g \star
	\mathbb{H})_{ijkl} = g_{ip}\, g_{jq}\, g_{kr}\, g_{ls}\,
	\mathbb{H}_{pqrs}$.}. For periodic lattices the symmetry group of the
pattern is known and finite, and \eqref{eq:neumann} directly reduces the
number of independent elastic moduli. Patterns that are neither periodic
nor statistically homogeneous escape this classical framework and fall
under the general heading of aperiodic order.

Following the standard terminology \cite{BaakeGrimm2013,trevino_aperiodic_2023}, a set
of prototiles is aperiodic when every tiling it admits is non-periodic:
the tile set itself precludes any translational symmetry. This property
is much stronger than the non-periodicity of a particular tiling. The
tiles of Penrose \cite{Penrose1979} and the recently discovered monotile
of Smith et al.\ \cite{Smith2023} both belong to this restricted class.
Within this class, quasi-periodic tilings form a structured sub-class. 
Despite the absence of periodicity, they retain long-range positional
order, revealed by a diffraction pattern consisting solely of discrete
Bragg peaks \cite{BaakeGrimm2013}. These peaks, however, require more
basis vectors than the dimension of the physical space to be indexed
--- five for the Penrose tiling --- and display the ten-fold rotational
symmetry forbidden for periodic crystals. Both features reflect the
fact that the tiling is the trace, in the plane, of a higher-dimensional
periodic lattice, here $\mathbb{Z}^5$. The two notions
are therefore not synonymous: an aperiodic tiling need not be
quasi-periodic, as illustrated by the Godrèche--Lançon--Billard tiling
built on the Penrose rhombi \cite{Lancon1988,trevino_aperiodic_2023}. The Penrose
tiling considered in this work is quasi-periodic and can be obtained
equivalently by matching rules, by substitution, or by the
cut-and-project method \cite{trevino_aperiodic_2023} based on the 
projection of unit segments joining points in $\mathbb{Z}^5$ which is described below. 
All these constructions are
deterministic, in contrast with the random-tiling sub-class, in which
the substitution rule is drawn stochastically \cite{GodrecheLuck1989} and
which we do not address here. A last geometric feature is relevant for
mechanics: the number of distinct edge lengths. In the Penrose (P3)
tiling considered here all rhombi share a common edge length $a$,
whereas the kite and dart tiles of the (P2) construction involve two
distinct edge lengths, whose ratio is the golden mean
$\tau = (1+\sqrt{5})/2$, thus introducing an additional length scale in
the geometry.

In order to associate a mechanical response with such a geometric
skeleton, one has to endow it with local interactions between its nodes.
Pair interactions along the edges alone cannot ensure the rigidity of a
generic planar tiling, due to zero-energy modes, and provide a single
stiffness scale, hence a single independent macroscopic modulus. The
addition of angular three-body interactions at the vertices, in the
simplest quadratic form of Kirkwood--Keating \cite{ostoja2007}, removes
the zero modes and provides a second independent modulus. This minimal
setting, previously used for the hat aperiodic monotile
\cite{rieger2024}, is the one adopted in the present work.  
It is complemented here by pure angular interactions, which 
decouple the changes of angles from those of lengths.

The cut-and-project construction identifies the vertices of the Penrose
tiling with the projection onto the physical space $\mathbb{R}^2$ of a
slice of the lattice $\mathbb{Z}^5$. This correspondence is purely
geometric: it transports points, not physics. Endowing the
five-dimensional lattice with mechanical interactions and projecting the
result does not define the mechanics of the planar tiling, whose elastic
energy involves the projected nodes and edges in $\mathbb{R}^2$ only.
The macroscopic properties of the tiling can therefore not be deduced
from those of a higher-dimensional periodic object; they must be
computed directly in the physical space. The embedding in $\mathbb{R}^5$
remains however a key theoretical tool, as it provides the
quasicrystalline structure used to prove the existence of the
homogenized limit for functionals defined on the Penrose geometry
\cite{braides2009}.

The elasticity of aperiodic order has been approached at two distinct scales.
At the scale of the material itself, the continuum elasticity of quasicrystals
supplements the ordinary (phonon) strain with additional phason degrees of
freedom inherited from the higher-dimensional embedding
\cite{lubensky1985,levine1985}. There the phason enters as a genuine mechanical
field: it carries its own elastic energy and, in the hydrodynamic description,
relaxes diffusively rather than propagating; this framework describes the
hydrodynamics of quasicrystalline matter rather than the response of a
structural skeleton. In the present structural setting the phason enters only
through the geometry: the position of the cut-and-project window in $E^\perp$
selects which tiling of the $(P3)$ class is realized --- the Sun and
Star configurations, the only two $(P3)$ tilings with a global 
center of five-fold symmetry, among them --- and the entire mechanical 
energy lives in the projected graph in $\mathbb{R}^2$.

At this structural scale the emphasis has instead been on lattices whose
geometry, rather than whose constituent, dictates the macroscopic behavior. For
the Penrose rhombus tiling endowed with central-force springs alone, Stenull and
Lubensky \cite{stenull2014} showed by counting arguments that the network is a
critical Maxwell lattice: generic patches carry internal mobilities and 
matching states of self-stress, and the associated central-force moduli 
are degenerate --- identically zero for the exact tiling, and reduced to 
a lone bulk modulus with vanishing shear under
generic randomization. Central-force interactions alone therefore cannot define a
two-parameter elastic continuum on the Penrose geometry, which motivates the
angular interactions retained here.

The computation of genuine effective moduli 
for planar aperiodic tilings has, so far, concentrated on the 
hat monotile: following its discovery \cite{Smith2023}, Clarke et al.
\cite{clarke2023} proposed an isotropic metamaterial with vanishing Poisson
ratio, finite-element characterizations
\cite{imediegwu2023-mechanical,imediegwu2023-computational} reported effective
moduli distinct from those of the periodic counterparts, and in a previous work
\cite{rieger2024} we computed the macroscopic elasticity of the hat tiling with
near-neighbour and Kirkwood--Keating interactions, establishing convergence
toward an isotropic continuum by means of an anisotropy index. For the Penrose
geometry, by contrast, the existence of a homogenized limit is guaranteed only at
the abstract level of the underlying functionals \cite{braides2009}, while its
effective elastic moduli --- and the isotropy of that limit --- have, to our
knowledge, not been computed.

The present paper addresses precisely this gap.
Building on the discrete near-neighbour and angular framework used 
for the hat tiling \cite{rieger2024}, we compute the macroscopic elasticity 
of the Penrose $P_3$ tiling skeleton and
test numerically both the existence and the isotropy of the homogenized limit.

In addition to the Kirkwood--Keating interaction used for the hat tiling 
\cite{rieger2024}, we also consider pure angular interactions, each of the 
two having its own advantages and drawbacks.
The Kirkwood--Keating interaction is simple, but it couples the changes of 
lengths and the changes of angles.
As a consequence, even for the regular triangular lattice, it does not cover 
the whole range of admissible isotropic elastic constants: the Poisson ratio 
is restricted to $(-\frac13,\frac13)$ instead of $(-1,1)$ (see Appendix~A).
Pure angular interactions, in which the energy depends only on the changes of 
the angles, cover this whole range for the triangular lattice.
They allow, however, a zero-energy macroscopic deformation when $k_1=0$, 
since a uniform dilation does not change the angles, so that the Hooke 
tensor is no longer positive-definite.
In contrast, the Kirkwood--Keating interaction partially accounts for 
the changes of lengths, so that the Hooke tensor remains positive-definite even when $k_1=0$.
Studying both models in parallel thus gives a wider range of macroscopic 
responses together with a check of the stability of the discrete structure.

The computational strategy relies on two properties of the $P_3$ class.
First, all tilings of this class are locally indistinguishable: any finite 
patch of one of them occurs, with the same frequency, in every other one.
The macroscopic moduli, if they exist, are therefore expected to be the 
same for all tilings of the class, i.e. for all values of the phason.
We test this property on random patches of a generic tiling, by 
following the decay of the anisotropy index \cite{rieger2024} with the size of the patches.
Second, the Sun and Star tilings possess a global center of five-fold rotational symmetry.
Five-fold symmetry is incompatible with any anisotropic two-dimensional Hooke tensor, so that group-theoretical arguments \cite{danescu1997} force the response computed on disks centered at the symmetry point to be exactly isotropic at every finite size.
We then compare the Lamé constants obtained along these centered 
sequences with the set averages over random patches of the generic, Sun and Star tilings.
Beyond these effective moduli, we map, as a function of the stiffness 
ratio $k_2/k_1$, the range for which the discrete structure is stable 
and the macroscopic Hooke tensor is positive-definite, and we delimit 
within it the sub-range yielding an auxetic (negative Poisson ratio) 
continuum, of direct interest for metamaterial design \cite{Naji2024}.

The paper is organized as follows.
Section~2 recalls the geometry of $P_3$ Penrose tilings, the cut-and-project 
construction and the phason parameter, introduces the Sun and Star configurations, 
and describes the large patches (disks of radius $400\simeq632a$, 
about $1.55\times10^{6}$ rhombi each) from which all computational domains are extracted.
Section~3 endows the tiling graph with near-neighbour interactions and 
with the two angular interactions (Kirkwood--Keating and pure angular).
Section~4 defines the macroscopic elasticity as the limit of Dirichlet 
boundary-value problems on an increasing sequence of domains and recalls the anisotropy index.
Section~5 presents the numerical results: the decay of the anisotropy 
index on random patches, the comparison between set-averaged and 
symmetry-centered Lamé constants, and the Young modulus and Poisson 
ratio as functions of the stiffness ratio, together with the stability 
of the discrete structure. Section~6 summarizes the results and 
discusses the general construction that emerges from this work.
Appendix~A recalls the elastic constants of the regular triangular 
lattice for the three interaction models.

%% file: Cut_and_project.tex
In this section we recall and illustrate the basic geometric features of various Penrose type tilings.
The original Penrose pattern $(P_1)$ has four types of tiles (pentagons, stars, boats and diamonds) and, as  most aperiodic tilings, it can be generated by using matching and inflation/deflation rules. Two additional classes were introduced a few years later : the {\em kite-and-dart} tiling $(P_2)$ and the {\em rhombus} tiling $(P_3)$ and Penrose showed (see \cite{gardner1977}) that there is a one-to-one correspondence between $(P_2)$ and certain rhombus patterns from the $(P_3)$ class. More precisely, $(P_2)$ tilings can be derived from $(P_3)$ tilings using local recombination and/or decorations.

The $(P_3)$ class tiling contains only two rhombuses, a {\em thin} one with angles $36^\circ$ and $144^\circ,$ and a {\em thick} one with angles $72^\circ$ and $108^\circ$ (Fig.1). Their sides are colored and arrowed (see Fig.1) and the building rule is that arrows and colors have to match between adjacent tiles. De Bruijn proved (\cite{debruijn1981,debruijn1981b}) that all $(P_3)$ tilings are in fact obtained using the {\em cut-and-project} method described hereafter.

\input{Fig1}
\input{Fig2}

\subsection{Cut and project method}
The cut and project method is a constructive path to generate aperiodic tilings as irrational cuts in higher dimension spaces. We start with the lattice of points with integers coordinates in $\mathbb{R}^5$ and denote by $E$ (the physical space) a two-dimensional subspace, normal to the direction $(1,1,1,1,1).$ We decompose $\mathbb{R}^5=E\oplus E^\perp$ and choose as {\em window} the cube\footnote{The closed cube $[0,1]^5$ works well for generic (non-singular) configurations; in the singular cases one works with the semi-open cube $[0,1)^5$ in order to have a unique connection graph in the physical space.} $W = [0,1]^5.$ Then, the vertices in the Penrose lattice are just projections of points in $\mathbb{Z}^5$ intercepted by a window of the form $v+W$ when $v\in E.$ Moreover, the graph of segments in the Penrose tiling is exactly the projection of unit segments joining points in $\mathbb{Z}^5$ for which both vertices are intercepted by the window. We notice here that the size of the window is essential in the Penrose construction: a too small window will provide a disconnected graph while a too large window will provide a graph containing self-intersections. An additional parameter, called {\em phason}, can be introduced so as to shift the window in the $E^\perp$ space before selection, i.e. to use $W_{\gamma} = \gamma + W$ instead of $W$ (which actually can be regarded as $W_0$). Different values of $\gamma$ will provide similar locally but different globally planar tilings. A phason gives a $(P_3)$ tiling if and only if the sum of its five components (in ${\mathbb R}^5$) is an integer; otherwise one obtains a {\em generalized} Penrose tiling, built with the same two rhombi and with the same thick/thin ratio, but containing additional vertex configurations. Such tilings are not considered here.

The Penrose tilings in the $(P_3)$ class share an interesting geometric property : for any value of the phason $\gamma\in E^\perp$ all tilings use the same building blocks - i.e., thin and thick rhombuses with vertex size independent of $\gamma$ - and the ratio between the number of thick and thin rhombuses tends to the golden mean $\tau=(1+\sqrt{5})/2$ as the size of the domain increase. This is a first indication that, under suitable attached physics they will share some common macroscopic properties. This property is however shared by the generalized Penrose tilings; the feature that guarantees common macroscopic properties within the $(P_3)$ class is their local indistinguishability: any finite patch of a $(P_3)$ tiling occurs, with the same frequency, in every other $(P_3)$ tiling.

Among the uncountably many configurations, the {\em Sun} and the {\em Star} \cite{Fernique2024} are the only two $(P_3)$ tilings with a global five-fold rotation symmetry point. In the pentagrid (dual) construction of de Bruijn \cite{debruijn1981,debruijn1981b}, which is equivalent to the cut-and-project method, they are obtained with all five components of the phason equal to $1/5$ (Sun) and to $2/5$ (Star). Other equal values give either the same two tilings rotated by $36^\circ$ ($3/5$ gives the Star, $4/5$ the Sun) or, for $0$, a singular configuration in which the five families of grid lines meet at the origin. The so-called Flower configuration, a tiling with a 10-fold rotation symmetry point, is not a $(P_3)$ tiling and is not considered here. As our goal is the study of the mechanical properties of the Penrose tiling skeleton, we first explore a generic $(P_3)$ configuration. But, since all $(P_3)$ tilings are locally indistinguishable, if our results indicate convergence to a macroscopic isotropic elastic law (see below), the macroscopic response can be equally obtained on the Star and/or Sun configurations. For these two tilings, along a sequence of particular domains centered at their global symmetry point, the isotropy is granted from the geometric symmetry and the computation of macroscopic moduli is significantly simplified.

In order to select the size of representative domains with respect to the rhombi distribution the next subsection study the spatial uniformity of the thick/thin rhombi distribution in random disks of increasing sizes obtained from a very large patch of the generic Penrose tiling. Fig.~\ref{fig:generic} shows three nested patches of this generic $(P_3)$ tiling, all centered at the origin.

\input{Fig3}

\subsection{Uniformity of the distribution of thin and thick rhombi}

To obtain a numerical value for the size of a domain where the spatial uniformity of the thick/thin rhombi distribution is achieved we plot the ratio $\rho:{\mathbb R}\times{\mathbb R}^2\rightarrow{\mathbb R}$ defined as
\begin{equation}
\rho(R,P)=\frac{\#(\textrm{thick rhombi})}{\#(\textrm{thin rhombi})}
\end{equation}
where the number of rhombi above is computed for each disk in the 20 realizations at fixed size $R$ but random center position $P.$
The disks have radii $R_k=7k$, $1\leq k\leq30$, in the units of the pentagrid construction, i.e. $R\simeq11a,\ldots,332a$, where $a=\sqrt{2/5}$ is the edge length of the rhombi.
Their centers are uniformly distributed in the disk of radius 150 centered at the origin, and all of them are extracted from a very large patch of $1.55\times10^6$ rhombi, a disk of radius $400\simeq632a$.
Fig \ref{figure-distribution} show the individual values for each realization (in red), the average value at fixed size (in black) and the theoretical expected value, i.e. the golden ratio.
\vspace*{0.5cm}

\input{distribution}

The results indicate a fast convergence toward the golden ratio which is the expected value for large domains. The average differs from the golden ratio by $\simeq7\times10^{-3}$ at $R\simeq11a$ and by less than $2\times10^{-4}$ for $R\gtrsim110a$, while the dispersion of the realizations decreases from $\simeq2\times10^{-2}$ to $\simeq2\times10^{-4}$. As a consequence, we choose to limit our numerical study of the convergence for the elastic macroscopic response to disks of radius $R\leq210\simeq332a$, extracted from disks of radius $400\simeq632a$, so that every computational domain lies entirely inside the patch.

%% file: Fig1.tex
\begin{figure}[H]
\centering
\begin{minipage}{.25\textwidth}
\begin{tikzpicture}[scale=1]
    \def\side{2}
    \begin{scope}[shift={(0,-1)}]
        \coordinate (A) at (0,0);
        \coordinate (B) at (\side,0);
        \coordinate (C) at ($(\side,0) + (72:\side)$);
        \coordinate (D) at (72:\side);
        \coordinate (B1) at (0.5*\side,0);
        \coordinate (C1) at ($(\side,0) + (72:0.5*\side)$);
        \coordinate (C2) at ($(72:\side) + (0:0.5*\side)$);
        \coordinate (D1) at (72:0.5*\side);
        \filldraw[fill=blue!30, draw=red!90!black, thick] (A) -- (B) -- (C) -- (D) -- cycle;
        \draw[-{stealth},very thick, red] (A) -- (B1);
        \draw[-,very thick, red] (A) -- (B);
        \draw[-{stealth},very thick, black] (B) -- (C1);
        \draw[-,very thick, black] (B) -- (C);
        \draw[-{stealth},very thick, red] (A) -- (D1);
        \draw[-,very thick, red] (A) -- (D);
        \draw[-{stealth},very thick, black] (D) -- (C2);
        \draw[-,very thick, black] (D) -- (C);
        \node at (0.5*\side, -0.3) {Thick Rhombus};
        \node at (0.5*\side, 2.3) {(a)};
    \end{scope}
    \begin{scope}[shift={(0,-3.0)}]
        \coordinate (A2) at (0,0);
        \coordinate (B2) at (\side,0);
        \coordinate (C2) at ($(\side,0) + (36:\side)$);
        \coordinate (D2) at (36:\side);
        \coordinate (B1) at (0.5*\side,0);
        \coordinate (C1) at ($(\side,0) + (36:0.5*\side)$);
        \coordinate (C3) at ($(36:\side) + (0:0.5*\side)$);
        \coordinate (D1) at (36:0.5*\side);
        \filldraw[fill=red!20, draw=red!90!black, thick] (A2) -- (B2) -- (C2) -- (D2) -- cycle;
        \draw[-{stealth},very thick, black] (A2) -- (B1);
        \draw[-,very thick, black] (A2) -- (B2);
        \draw[-{stealth},very thick, black] (C2) -- (C1);
        \draw[-,very thick, black] (B2) -- (C2);
        \draw[-{stealth},very thick, red] (A2) -- (D1);
        \draw[-,very thick, red] (A2) -- (D2);
        \draw[-{stealth},very thick, red] (C2) -- (C3);
        \draw[-,very thick, red] (D2) -- (C2);
        \node at (1.4, -0.3) {Thin Rhombus};
    \end{scope}
\end{tikzpicture}
\end{minipage}
\begin{minipage}{.30\textwidth}
\begin{tikzpicture}[scale=1.7]
\node at (0., 1.1) {(b)};
\begin{scope}[very thick,decoration={markings,mark=at position 0.5 with {\arrow{stealth}}}] 
   \filldraw[fill=blue!30, thick] (-0.668019, -1.09355) -- (-1.17969, -0.721801) -- (-0.984247, -0.1203) -- (-0.472579, -0.492048) -- cycle; 
   \filldraw[fill=blue!30, thick] (0.0390879, -0.1203) -- (-0.472579, 0.251448) -- (-0.27714, 0.852949) -- (0.234527, 0.481201) -- cycle; 
   \filldraw[fill=blue!30, thick] (0.0390879, -0.1203) -- (0.234527, -0.721801) -- (0.866983, -0.721801) -- (0.671543, -0.1203) -- cycle;  
   \filldraw[fill=blue!30, thick] (0.0390879, -0.1203) -- (0.234527, 0.481201) -- (0.866983, 0.481201) -- (0.671543, -0.1203) -- cycle; 
   \filldraw[fill=blue!30, thick] (-0.472579, -0.492048) -- (-0.984247, -0.1203) -- (-0.472579, 0.251448) -- (0.0390879, -0.1203) -- cycle;
   \filldraw[fill=blue!30, thick] (-0.472579, -0.492048) -- (-0.27714, -1.09355)  -- (0.234527, -0.721801) -- (0.0390879, -0.1203) -- cycle;
   \filldraw[fill=red!20, thick] (1.18321, -0.492048) -- (0.671543, -0.1203) -- (0.866983, -0.721801) --( 1.37865, -1.09355) -- cycle; 
   \filldraw[fill=red!20, thick] (0.234527, 0.481201) -- (-0.27714, 0.852949) -- (0.355316, 0.852949) -- (0.866983, 0.481201) -- cycle;  
   \filldraw[fill=red!20, thick] (-0.668019, -1.09355) -- (-0.472579, -1.69505) -- (-0.27714, -1.09355) -- (-0.472579, -0.492048) -- cycle;  
   \filldraw[fill=red!20, thick] (-0.472579, 0.251448) -- (-0.27714, 0.852949) -- (-0.788807, 0.481201) -- (-0.984247, -0.1203) -- cycle;
   \filldraw[fill=red!20, thick]  (0.234527, -0.721801) -- (-0.27714, -1.09355) -- (0.355316, -1.09355) -- (0.866983, -0.721801) -- cycle;
   \node[text=black] at (-0.47,-1.1) {\Large{!!}};
   \draw[postaction={decorate}] (-0.472579, 0.251448) -- (0.0390879, -0.1203) ;
   \draw[postaction={decorate}] (0.234527, 0.481201) -- (0.0390879, -0.1203) ;
   \draw[postaction={decorate}] (0.234527, -0.721801) -- (0.0390879, -0.1203) ;
   \draw[postaction={decorate}] (-0.472579, -0.492048) -- (0.0390879, -0.1203) ;
   \draw[postaction={decorate},red] (-0.27714, -1.09355) -- (-0.472579, -0.492048) ;
   \draw[postaction={decorate}] (0.671543, -0.1203) -- (0.0390879, -0.1203) ;
   \end{scope}
   \end{tikzpicture}
    \end{minipage}
\begin{minipage}{.30\textwidth}
\begin{tikzpicture}[scale=1.7]
\node at (0., 1.1) {(c)};
\begin{scope}[very thick,decoration={markings,mark=at position 0.75 with {\arrow{stealth}}}] 
   \filldraw[fill=blue!30, thick] (-0.668019, -1.09355) -- (-1.17969, -0.721801) -- (-0.984247, -0.1203) -- (-0.472579, -0.492048) -- cycle; 
   \filldraw[fill=blue!30, thick] (0.0390879, -0.1203) -- (-0.472579, 0.251448) -- (-0.27714, 0.852949) -- (0.234527, 0.481201) -- cycle; 
   \filldraw[fill=blue!30, thick] (0.0390879, -0.1203) -- (0.234527, -0.721801) -- (0.866983, -0.721801) -- (0.671543, -0.1203) -- cycle;  
   \filldraw[fill=blue!30, thick] (0.0390879, -0.1203) -- (0.234527, 0.481201) -- (0.866983, 0.481201) -- (0.671543, -0.1203) -- cycle; 
   \filldraw[fill=blue!30, thick] (-0.472579, -0.492048) -- (-0.984247, -0.1203) -- (-0.472579, 0.251448) -- (0.0390879, -0.1203) -- cycle;
   \filldraw[fill=blue!30, thick] (-0.472579, -0.492048) -- (-0.27714, -1.09355)  -- (0.234527, -0.721801) -- (0.0390879, -0.1203) -- cycle;
   \filldraw[fill=red!20, thick] (1.18321, -0.492048) -- (0.671543, -0.1203) -- (0.866983, -0.721801) --( 1.37865, -1.09355) -- cycle; 
   \filldraw[fill=red!20, thick] (0.234527, 0.481201) -- (-0.27714, 0.852949) -- (0.355316, 0.852949) -- (0.866983, 0.481201) -- cycle;  
   \filldraw[fill=red!20, thick] (-0.668019, -1.09355) -- (-0.472579, -1.69505) -- (-0.27714, -1.09355) -- (-0.472579, -0.492048) -- cycle;  
   \filldraw[fill=red!20, thick] (-0.472579, 0.251448) -- (-0.27714, 0.852949) -- (-0.788807, 0.481201) -- (-0.984247, -0.1203) -- cycle;
   \filldraw[fill=red!20, thick]  (0.234527, -0.721801) -- (-0.27714, -1.09355) -- (0.355316, -1.09355) -- (0.866983, -0.721801) -- cycle;
   \draw[postaction={decorate},red] (0.671543, -0.1203) -- (0.0390879, -0.1203) ;
   \draw[postaction={decorate},red] (0.0390879, -0.1203) -- (-0.472579, 0.251448) ;
   \draw[postaction={decorate},red] (0.0390879, -0.1203) -- (0.234527, 0.481201) ;
   \draw[postaction={decorate},red] (0.0390879, -0.1203) -- (0.234527, -0.721801) ;
   \draw[postaction={decorate},red] (0.0390879, -0.1203) -- (-0.472579, -0.492048)  ;
   \draw[postaction={decorate},black] (-0.472579, 0.251448) -- (-0.27714, 0.852949) ;
   \node[text=black] at (-0.65, 0.35)  {\Large{!!}};
   \end{scope}
   \end{tikzpicture}
    \end{minipage}    
    \label{incopatible_arrow}
    \caption{In (a) the thin and thick colored and arrowed rhombuses used to build the aperiodic $(P_3)$ class tilings (left) and a small patch (11 rhombuses) of an illustration of a planar tiling which does not belong to the $(P_3)$ class. Both choices of color arrowed thick rhombuses provide vertices incompatible with the building rule : in (b), converging black arrows at intersection point of thick rhombuses requires a red arrow converging to a $36^\circ$ degree angle of a thin rhombus, which is incompatible with arrows in (a). In (c), the second choice of diverging red arrows at intersection point of thick rhombuses, requires a black arrow converging to a $36^\circ$ angle of a thin rhombus, once again incompatible with (a).}
\end{figure}
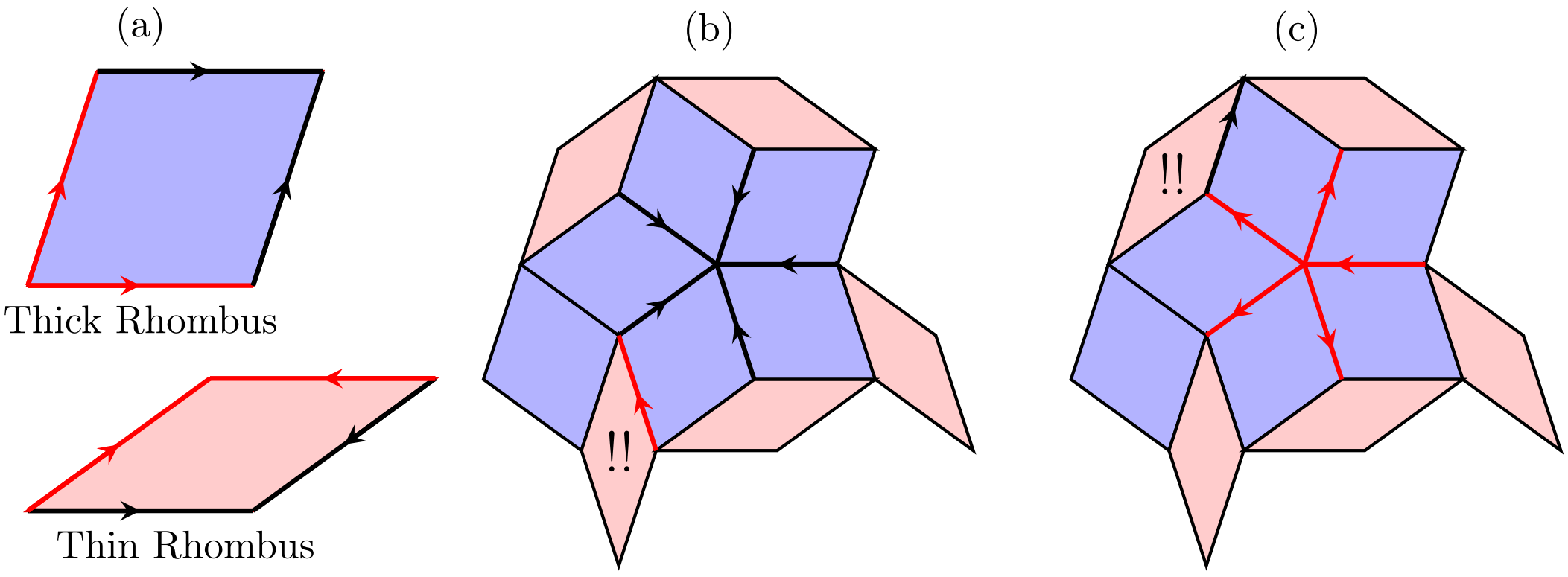

%% file: Fig2.tex
\begin{figure}[H]
\centering
\begin{minipage}{0.48\textwidth}
\begin{tikzpicture}[scale=1.7]
\begin{scope}[very thick,decoration={markings,mark=at position 0.75 with {\arrow{stealth}}}]
\input{fig2_panel_a}
\node at (-1.8, 1.8) {(a)};
\end{scope}
\end{tikzpicture}
\end{minipage}
\begin{minipage}{0.48\textwidth}
\begin{tikzpicture}[scale=1.7]
\begin{scope}[very thick,decoration={markings,mark=at position 0.75 with {\arrow{stealth}}}]
\input{fig2_panel_b}
\node at (-1.8, 1.8) {(b)};
\end{scope}
\end{tikzpicture}
\end{minipage}
    \label{compatible_arrow}
\caption{Two particular high-symmetry configurations obtained by using the cut-and-project method : (a) the Sun tiling \cite{Fernique2024}, obtained using a phason $\gamma=\pi_{E^\perp}(\frac15,\frac15,\frac15,\frac15,\frac15)=(0,0,\frac{1}{\sqrt5})$ and (b) the Star tiling \cite{Fernique2024}, obtained using a phason $\gamma=\pi_{E^\perp}(\frac25,\frac25,\frac25,\frac25,\frac25)=(0,0,\frac{2}{\sqrt5})$. Both (i) have a global five-fold rotational symmetry with respect to the origin and (ii) are compatible with the colored-arrow rules of De Bruijn (\cite{debruijn1981,debruijn1981b}).
}
\end{figure}
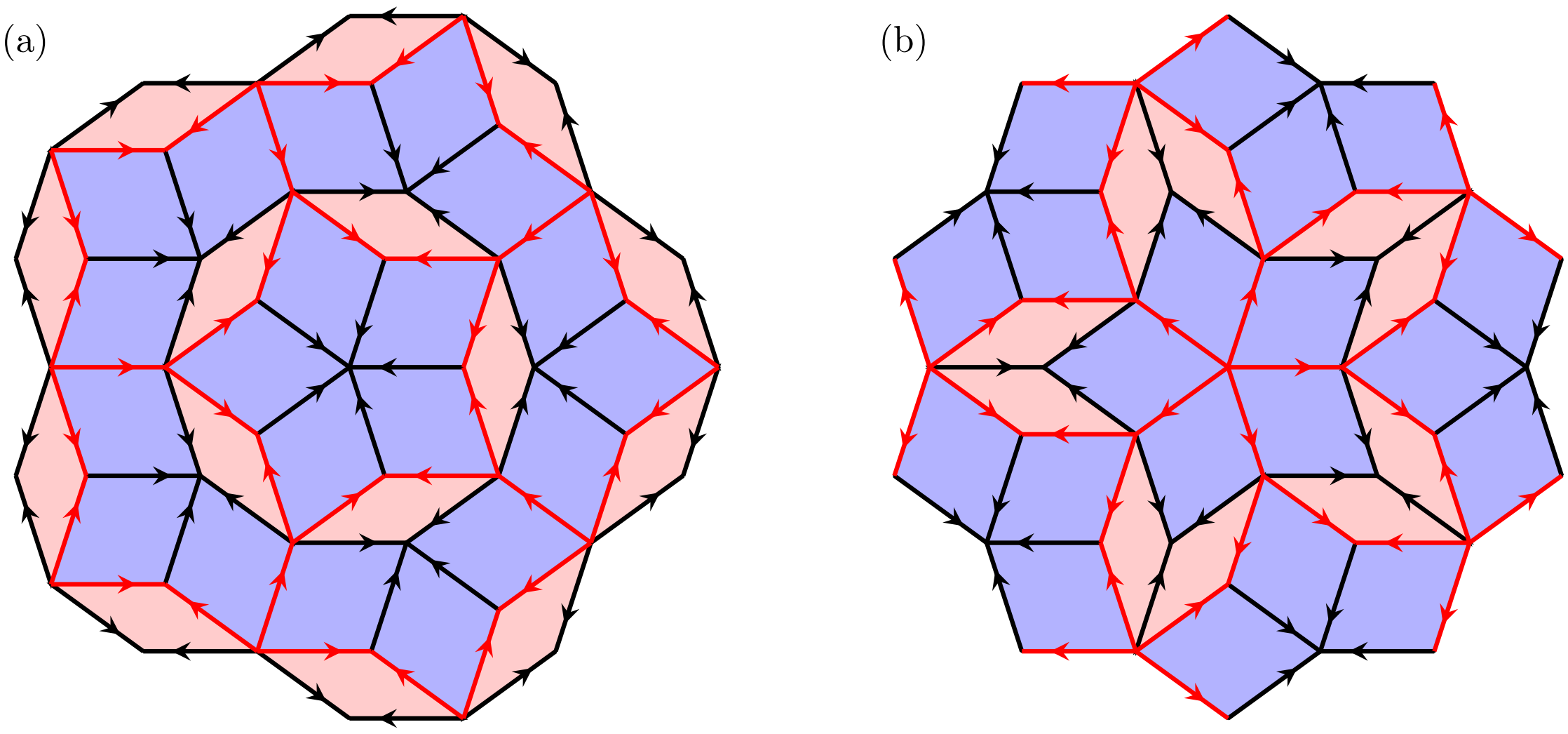

%% file: fig2_panel_a.tex
\filldraw[fill=blue!30, thick] (-1.65579,-1.203) -- (-1.02333,-1.203) -- (-0.827895,-0.601501) -- (-1.46035,-0.601501) -- cycle;
\filldraw[fill=blue!30, thick] (-1.65579,0) -- (-1.02333,0) -- (-0.827895,0.601501) -- (-1.46035,0.601501) -- cycle;
\filldraw[fill=blue!30, thick] (-0.511667,-1.57475) -- (0.120788,-1.57475) -- (0.316228,-0.973249) -- (-0.316228,-0.973249) -- cycle;
\filldraw[fill=blue!30, thick] (0,0) -- (0.632456,0) -- (0.827895,0.601501) -- (0.19544,0.601501) -- cycle;
\filldraw[fill=red!20, thick] (-1.14412,-1.57475) -- (-0.511667,-1.57475) -- (-1.02333,-1.203) -- (-1.65579,-1.203) -- cycle;
\filldraw[fill=red!20, thick] (0,-1.9465) -- (0.632456,-1.9465) -- (0.120788,-1.57475) -- (-0.511667,-1.57475) -- cycle;
\filldraw[fill=red!20, thick] (0.19544,0.601501) -- (0.827895,0.601501) -- (0.316228,0.973249) -- (-0.316228,0.973249) -- cycle;
\filldraw[fill=red!20, thick] (-1.14412,1.57475) -- (-0.511667,1.57475) -- (-1.02333,1.203) -- (-1.65579,1.203) -- cycle;
\filldraw[fill=red!20, thick] (0,1.9465) -- (0.632456,1.9465) -- (0.120788,1.57475) -- (-0.511667,1.57475) -- cycle;
\filldraw[fill=red!20, thick] (0.19544,-0.601501) -- (0.827895,-0.601501) -- (0.316228,-0.973249) -- (-0.316228,-0.973249) -- cycle;
\filldraw[fill=blue!30, thick] (-1.65579,1.203) -- (-1.02333,1.203) -- (-0.827895,0.601501) -- (-1.46035,0.601501) -- cycle;
\filldraw[fill=blue!30, thick] (-1.65579,0) -- (-1.02333,0) -- (-0.827895,-0.601501) -- (-1.46035,-0.601501) -- cycle;
\filldraw[fill=blue!30, thick] (-0.511667,1.57475) -- (0.120788,1.57475) -- (0.316228,0.973249) -- (-0.316228,0.973249) -- cycle;
\filldraw[fill=blue!30, thick] (0,0) -- (0.632456,0) -- (0.827895,-0.601501) -- (0.19544,-0.601501) -- cycle;
\filldraw[fill=blue!30, thick] (0.632456,-1.9465) -- (0.827895,-1.345) -- (0.316228,-0.973249) -- (0.120788,-1.57475) -- cycle;
\filldraw[fill=blue!30, thick] (-0.511667,-1.57475) -- (-0.316228,-0.973249) -- (-0.827895,-0.601501) -- (-1.02333,-1.203) -- cycle;
\filldraw[fill=blue!30, thick] (1.33956,-0.973249) -- (1.535,-0.371748) -- (1.02333,0) -- (0.827895,-0.601501) -- cycle;
\filldraw[fill=blue!30, thick] (0,0) -- (0.19544,0.601501) -- (-0.316228,0.973249) -- (-0.511667,0.371748) -- cycle;
\filldraw[fill=red!20, thick] (1.14412,-1.57475) -- (1.33956,-0.973249) -- (0.827895,-1.345) -- (0.632456,-1.9465) -- cycle;
\filldraw[fill=red!20, thick] (1.85123,-0.601501) -- (2.04667,0) -- (1.535,-0.371748) -- (1.33956,-0.973249) -- cycle;
\filldraw[fill=red!20, thick] (-0.511667,0.371748) -- (-0.316228,0.973249) -- (-0.827895,0.601501) -- (-1.02333,0) -- cycle;
\filldraw[fill=red!20, thick] (-1.85123,-0.601501) -- (-1.65579,0) -- (-1.46035,-0.601501) -- (-1.65579,-1.203) -- cycle;
\filldraw[fill=red!20, thick] (-1.85123,0.601501) -- (-1.65579,1.203) -- (-1.46035,0.601501) -- (-1.65579,0) -- cycle;
\filldraw[fill=red!20, thick] (0.632456,0) -- (0.827895,0.601501) -- (1.02333,0) -- (0.827895,-0.601501) -- cycle;
\filldraw[fill=blue!30, thick] (2.04667,0) -- (1.535,0.371748) -- (1.02333,0) -- (1.535,-0.371748) -- cycle;
\filldraw[fill=blue!30, thick] (1.33956,-0.973249) -- (0.827895,-0.601501) -- (0.316228,-0.973249) -- (0.827895,-1.345) -- cycle;
\filldraw[fill=blue!30, thick] (1.33956,0.973249) -- (0.827895,1.345) -- (0.316228,0.973249) -- (0.827895,0.601501) -- cycle;
\filldraw[fill=blue!30, thick] (0,0) -- (-0.511667,0.371748) -- (-1.02333,0) -- (-0.511667,-0.371748) -- cycle;
\filldraw[fill=red!20, thick] (1.85123,0.601501) -- (1.33956,0.973249) -- (1.535,0.371748) -- (2.04667,0) -- cycle;
\filldraw[fill=red!20, thick] (1.14412,1.57475) -- (0.632456,1.9465) -- (0.827895,1.345) -- (1.33956,0.973249) -- cycle;
\filldraw[fill=red!20, thick] (-0.511667,-0.371748) -- (-1.02333,0) -- (-0.827895,-0.601501) -- (-0.316228,-0.973249) -- cycle;
\filldraw[fill=blue!30, thick] (0.632456,1.9465) -- (0.120788,1.57475) -- (0.316228,0.973249) -- (0.827895,1.345) -- cycle;
\filldraw[fill=blue!30, thick] (1.33956,0.973249) -- (0.827895,0.601501) -- (1.02333,0) -- (1.535,0.371748) -- cycle;
\filldraw[fill=blue!30, thick] (-0.511667,1.57475) -- (-1.02333,1.203) -- (-0.827895,0.601501) -- (-0.316228,0.973249) -- cycle;
\filldraw[fill=blue!30, thick] (0,0) -- (-0.511667,-0.371748) -- (-0.316228,-0.973249) -- (0.19544,-0.601501) -- cycle;
\draw[postaction={decorate},black] (-1.65579,-1.203) -- (-1.85123,-0.6015);
\draw[postaction={decorate},black] (-1.65579,0) -- (-1.85123,-0.6015);
\draw[postaction={decorate},black] (-1.65579,0) -- (-1.85123,0.6015);
\draw[postaction={decorate},black] (-1.65579,1.203) -- (-1.85123,0.6015);
\draw[postaction={decorate},black] (-1.65579,-1.203) -- (-1.14412,-1.57475);
\draw[postaction={decorate},black] (-1.65579,1.203) -- (-1.14412,1.57475);
\draw[postaction={decorate},black] (-1.46035,-0.6015) -- (-0.8279,-0.6015);
\draw[postaction={decorate},black] (-1.46035,0.6015) -- (-0.8279,0.6015);
\draw[postaction={decorate},black] (-0.51167,-1.57475) -- (-1.14412,-1.57475);
\draw[postaction={decorate},black] (-0.51167,1.57475) -- (-1.14412,1.57475);
\draw[postaction={decorate},black] (-1.02333,-1.203) -- (-0.8279,-0.6015);
\draw[postaction={decorate},black] (-1.02333,0) -- (-0.8279,-0.6015);
\draw[postaction={decorate},black] (-1.02333,0) -- (-0.8279,0.6015);
\draw[postaction={decorate},black] (-1.02333,1.203) -- (-0.8279,0.6015);
\draw[postaction={decorate},black] (-0.31623,-0.97325) -- (-0.8279,-0.6015);
\draw[postaction={decorate},black] (-0.31623,0.97325) -- (-0.8279,0.6015);
\draw[postaction={decorate},black] (-0.51167,-1.57475) -- (0,-1.9465);
\draw[postaction={decorate},black] (-0.51167,-0.37175) -- (0,0);
\draw[postaction={decorate},black] (-0.51167,0.37175) -- (0,0);
\draw[postaction={decorate},black] (-0.51167,1.57475) -- (0,1.9465);
\draw[postaction={decorate},black] (-0.31623,-0.97325) -- (0.31623,-0.97325);
\draw[postaction={decorate},black] (-0.31623,0.97325) -- (0.31623,0.97325);
\draw[postaction={decorate},black] (0.63246,-1.9465) -- (0,-1.9465);
\draw[postaction={decorate},black] (0.19544,-0.6015) -- (0,0);
\draw[postaction={decorate},black] (0.19544,0.6015) -- (0,0);
\draw[postaction={decorate},black] (0.63246,0) -- (0,0);
\draw[postaction={decorate},black] (0.63246,1.9465) -- (0,1.9465);
\draw[postaction={decorate},black] (0.12079,-1.57475) -- (0.31623,-0.97325);
\draw[postaction={decorate},black] (0.12079,1.57475) -- (0.31623,0.97325);
\draw[postaction={decorate},black] (0.8279,-1.345) -- (0.31623,-0.97325);
\draw[postaction={decorate},black] (0.8279,-0.6015) -- (0.31623,-0.97325);
\draw[postaction={decorate},black] (0.8279,0.6015) -- (0.31623,0.97325);
\draw[postaction={decorate},black] (0.8279,1.345) -- (0.31623,0.97325);
\draw[postaction={decorate},black] (0.63246,-1.9465) -- (1.14412,-1.57475);
\draw[postaction={decorate},black] (0.63246,1.9465) -- (1.14412,1.57475);
\draw[postaction={decorate},black] (0.8279,-0.6015) -- (1.02333,0);
\draw[postaction={decorate},black] (0.8279,0.6015) -- (1.02333,0);
\draw[postaction={decorate},black] (1.535,-0.37175) -- (1.02333,0);
\draw[postaction={decorate},black] (1.535,0.37175) -- (1.02333,0);
\draw[postaction={decorate},black] (1.33956,-0.97325) -- (1.14412,-1.57475);
\draw[postaction={decorate},black] (1.33956,0.97325) -- (1.14412,1.57475);
\draw[postaction={decorate},black] (1.33956,-0.97325) -- (1.85123,-0.6015);
\draw[postaction={decorate},black] (1.33956,0.97325) -- (1.85123,0.6015);
\draw[postaction={decorate},black] (2.04667,0) -- (1.85123,-0.6015);
\draw[postaction={decorate},black] (2.04667,0) -- (1.85123,0.6015);
\draw[postaction={decorate},red] (-1.65579,-1.203) -- (-1.46035,-0.6015);
\draw[postaction={decorate},red] (-1.65579,-1.203) -- (-1.02333,-1.203);
\draw[postaction={decorate},red] (-1.65579,0) -- (-1.46035,-0.6015);
\draw[postaction={decorate},red] (-1.65579,0) -- (-1.46035,0.6015);
\draw[postaction={decorate},red] (-1.65579,0) -- (-1.02333,0);
\draw[postaction={decorate},red] (-1.65579,1.203) -- (-1.46035,0.6015);
\draw[postaction={decorate},red] (-1.65579,1.203) -- (-1.02333,1.203);
\draw[postaction={decorate},red] (-0.51167,-1.57475) -- (-1.02333,-1.203);
\draw[postaction={decorate},red] (-1.02333,0) -- (-0.51167,-0.37175);
\draw[postaction={decorate},red] (-1.02333,0) -- (-0.51167,0.37175);
\draw[postaction={decorate},red] (-0.51167,1.57475) -- (-1.02333,1.203);
\draw[postaction={decorate},red] (-0.51167,-1.57475) -- (-0.31623,-0.97325);
\draw[postaction={decorate},red] (-0.51167,-1.57475) -- (0.12079,-1.57475);
\draw[postaction={decorate},red] (-0.31623,-0.97325) -- (-0.51167,-0.37175);
\draw[postaction={decorate},red] (-0.31623,0.97325) -- (-0.51167,0.37175);
\draw[postaction={decorate},red] (-0.51167,1.57475) -- (-0.31623,0.97325);
\draw[postaction={decorate},red] (-0.51167,1.57475) -- (0.12079,1.57475);
\draw[postaction={decorate},red] (-0.31623,-0.97325) -- (0.19544,-0.6015);
\draw[postaction={decorate},red] (-0.31623,0.97325) -- (0.19544,0.6015);
\draw[postaction={decorate},red] (0.63246,-1.9465) -- (0.12079,-1.57475);
\draw[postaction={decorate},red] (0.63246,1.9465) -- (0.12079,1.57475);
\draw[postaction={decorate},red] (0.8279,-0.6015) -- (0.19544,-0.6015);
\draw[postaction={decorate},red] (0.8279,0.6015) -- (0.19544,0.6015);
\draw[postaction={decorate},red] (0.63246,-1.9465) -- (0.8279,-1.345);
\draw[postaction={decorate},red] (0.8279,-0.6015) -- (0.63246,0);
\draw[postaction={decorate},red] (0.8279,0.6015) -- (0.63246,0);
\draw[postaction={decorate},red] (0.63246,1.9465) -- (0.8279,1.345);
\draw[postaction={decorate},red] (1.33956,-0.97325) -- (0.8279,-1.345);
\draw[postaction={decorate},red] (1.33956,-0.97325) -- (0.8279,-0.6015);
\draw[postaction={decorate},red] (1.33956,0.97325) -- (0.8279,0.6015);
\draw[postaction={decorate},red] (1.33956,0.97325) -- (0.8279,1.345);
\draw[postaction={decorate},red] (1.33956,-0.97325) -- (1.535,-0.37175);
\draw[postaction={decorate},red] (1.33956,0.97325) -- (1.535,0.37175);
\draw[postaction={decorate},red] (2.04667,0) -- (1.535,-0.37175);
\draw[postaction={decorate},red] (2.04667,0) -- (1.535,0.37175);

%% file: fig2_panel_b.tex
\filldraw[fill=blue!30, thick] (-1.33956,-0.973249) -- (-0.707107,-0.973249) -- (-0.511667,-0.371748) -- (-1.14412,-0.371748) -- cycle;
\filldraw[fill=blue!30, thick] (-1.33956,0.973249) -- (-0.707107,0.973249) -- (-0.511667,1.57475) -- (-1.14412,1.57475) -- cycle;
\filldraw[fill=blue!30, thick] (0.511667,-1.57475) -- (1.14412,-1.57475) -- (1.33956,-0.973249) -- (0.707107,-0.973249) -- cycle;
\filldraw[fill=blue!30, thick] (0,0) -- (0.632456,0) -- (0.827895,0.601501) -- (0.19544,0.601501) -- cycle;
\filldraw[fill=red!20, thick] (-1.14412,-0.371748) -- (-0.511667,-0.371748) -- (-1.02333,0) -- (-1.65579,0) -- cycle;
\filldraw[fill=red!20, thick] (0.707107,-0.973249) -- (1.33956,-0.973249) -- (0.827895,-0.601501) -- (0.19544,-0.601501) -- cycle;
\filldraw[fill=red!20, thick] (-1.14412,0.371748) -- (-0.511667,0.371748) -- (-1.02333,0) -- (-1.65579,0) -- cycle;
\filldraw[fill=red!20, thick] (0.707107,0.973249) -- (1.33956,0.973249) -- (0.827895,0.601501) -- (0.19544,0.601501) -- cycle;
\filldraw[fill=blue!30, thick] (-1.33956,0.973249) -- (-0.707107,0.973249) -- (-0.511667,0.371748) -- (-1.14412,0.371748) -- cycle;
\filldraw[fill=blue!30, thick] (-1.33956,-0.973249) -- (-0.707107,-0.973249) -- (-0.511667,-1.57475) -- (-1.14412,-1.57475) -- cycle;
\filldraw[fill=blue!30, thick] (0.511667,1.57475) -- (1.14412,1.57475) -- (1.33956,0.973249) -- (0.707107,0.973249) -- cycle;
\filldraw[fill=blue!30, thick] (0,0) -- (0.632456,0) -- (0.827895,-0.601501) -- (0.19544,-0.601501) -- cycle;
\filldraw[fill=blue!30, thick] (0.511667,-1.57475) -- (0.707107,-0.973249) -- (0.19544,-0.601501) -- (0,-1.203) -- cycle;
\filldraw[fill=blue!30, thick] (-1.33956,-0.973249) -- (-1.14412,-0.371748) -- (-1.65579,0) -- (-1.85123,-0.601501) -- cycle;
\filldraw[fill=blue!30, thick] (1.65579,0) -- (1.85123,0.601501) -- (1.33956,0.973249) -- (1.14412,0.371748) -- cycle;
\filldraw[fill=blue!30, thick] (0,0) -- (0.19544,0.601501) -- (-0.316228,0.973249) -- (-0.511667,0.371748) -- cycle;
\filldraw[fill=red!20, thick] (0,-1.203) -- (0.19544,-0.601501) -- (-0.316228,-0.973249) -- (-0.511667,-1.57475) -- cycle;
\filldraw[fill=red!20, thick] (1.14412,0.371748) -- (1.33956,0.973249) -- (0.827895,0.601501) -- (0.632456,0) -- cycle;
\filldraw[fill=red!20, thick] (-0.707107,-0.973249) -- (-0.511667,-0.371748) -- (-0.316228,-0.973249) -- (-0.511667,-1.57475) -- cycle;
\filldraw[fill=red!20, thick] (-0.707107,0.973249) -- (-0.511667,1.57475) -- (-0.316228,0.973249) -- (-0.511667,0.371748) -- cycle;
\filldraw[fill=blue!30, thick] (1.65579,0) -- (1.14412,0.371748) -- (0.632456,0) -- (1.14412,-0.371748) -- cycle;
\filldraw[fill=blue!30, thick] (0.511667,-1.57475) -- (0,-1.203) -- (-0.511667,-1.57475) -- (0,-1.9465) -- cycle;
\filldraw[fill=blue!30, thick] (0.511667,1.57475) -- (0,1.9465) -- (-0.511667,1.57475) -- (0,1.203) -- cycle;
\filldraw[fill=blue!30, thick] (0,0) -- (-0.511667,0.371748) -- (-1.02333,0) -- (-0.511667,-0.371748) -- cycle;
\filldraw[fill=red!20, thick] (1.14412,-0.371748) -- (0.632456,0) -- (0.827895,-0.601501) -- (1.33956,-0.973249) -- cycle;
\filldraw[fill=red!20, thick] (0,1.203) -- (-0.511667,1.57475) -- (-0.316228,0.973249) -- (0.19544,0.601501) -- cycle;
\filldraw[fill=blue!30, thick] (0.511667,1.57475) -- (0,1.203) -- (0.19544,0.601501) -- (0.707107,0.973249) -- cycle;
\filldraw[fill=blue!30, thick] (1.65579,0) -- (1.14412,-0.371748) -- (1.33956,-0.973249) -- (1.85123,-0.601501) -- cycle;
\filldraw[fill=blue!30, thick] (-1.33956,0.973249) -- (-1.85123,0.601501) -- (-1.65579,0) -- (-1.14412,0.371748) -- cycle;
\filldraw[fill=blue!30, thick] (0,0) -- (-0.511667,-0.371748) -- (-0.316228,-0.973249) -- (0.19544,-0.601501) -- cycle;
\draw[postaction={decorate},black] (-1.85123,-0.6015) -- (-1.33956,-0.97325);
\draw[postaction={decorate},black] (-1.85123,0.6015) -- (-1.33956,0.97325);
\draw[postaction={decorate},black] (-1.65579,0) -- (-1.02333,0);
\draw[postaction={decorate},black] (-1.14412,-1.57475) -- (-1.33956,-0.97325);
\draw[postaction={decorate},black] (-1.14412,-0.37175) -- (-1.33956,-0.97325);
\draw[postaction={decorate},black] (-0.70711,-0.97325) -- (-1.33956,-0.97325);
\draw[postaction={decorate},black] (-1.14412,0.37175) -- (-1.33956,0.97325);
\draw[postaction={decorate},black] (-1.14412,1.57475) -- (-1.33956,0.97325);
\draw[postaction={decorate},black] (-0.70711,0.97325) -- (-1.33956,0.97325);
\draw[postaction={decorate},black] (-0.51167,-0.37175) -- (-1.02333,0);
\draw[postaction={decorate},black] (-0.51167,0.37175) -- (-1.02333,0);
\draw[postaction={decorate},black] (-0.51167,-1.57475) -- (-0.31623,-0.97325);
\draw[postaction={decorate},black] (-0.51167,-0.37175) -- (-0.31623,-0.97325);
\draw[postaction={decorate},black] (-0.51167,0.37175) -- (-0.31623,0.97325);
\draw[postaction={decorate},black] (-0.51167,1.57475) -- (-0.31623,0.97325);
\draw[postaction={decorate},black] (0.19544,-0.6015) -- (-0.31623,-0.97325);
\draw[postaction={decorate},black] (0.19544,0.6015) -- (-0.31623,0.97325);
\draw[postaction={decorate},black] (0,-1.9465) -- (0.51167,-1.57475);
\draw[postaction={decorate},black] (0,-1.203) -- (0.51167,-1.57475);
\draw[postaction={decorate},black] (0,1.203) -- (0.51167,1.57475);
\draw[postaction={decorate},black] (0,1.9465) -- (0.51167,1.57475);
\draw[postaction={decorate},black] (0.19544,-0.6015) -- (0.8279,-0.6015);
\draw[postaction={decorate},black] (0.19544,0.6015) -- (0.8279,0.6015);
\draw[postaction={decorate},black] (0.70711,-0.97325) -- (0.51167,-1.57475);
\draw[postaction={decorate},black] (1.14412,-1.57475) -- (0.51167,-1.57475);
\draw[postaction={decorate},black] (0.70711,0.97325) -- (0.51167,1.57475);
\draw[postaction={decorate},black] (1.14412,1.57475) -- (0.51167,1.57475);
\draw[postaction={decorate},black] (0.63246,0) -- (0.8279,-0.6015);
\draw[postaction={decorate},black] (0.63246,0) -- (0.8279,0.6015);
\draw[postaction={decorate},black] (1.33956,-0.97325) -- (0.8279,-0.6015);
\draw[postaction={decorate},black] (1.33956,0.97325) -- (0.8279,0.6015);
\draw[postaction={decorate},black] (1.14412,-0.37175) -- (1.65579,0);
\draw[postaction={decorate},black] (1.14412,0.37175) -- (1.65579,0);
\draw[postaction={decorate},black] (1.85123,-0.6015) -- (1.65579,0);
\draw[postaction={decorate},black] (1.85123,0.6015) -- (1.65579,0);
\draw[postaction={decorate},red] (-1.65579,0) -- (-1.85123,-0.6015);
\draw[postaction={decorate},red] (-1.65579,0) -- (-1.85123,0.6015);
\draw[postaction={decorate},red] (-1.65579,0) -- (-1.14412,-0.37175);
\draw[postaction={decorate},red] (-1.65579,0) -- (-1.14412,0.37175);
\draw[postaction={decorate},red] (-0.51167,-1.57475) -- (-1.14412,-1.57475);
\draw[postaction={decorate},red] (-0.51167,-0.37175) -- (-1.14412,-0.37175);
\draw[postaction={decorate},red] (-0.51167,0.37175) -- (-1.14412,0.37175);
\draw[postaction={decorate},red] (-0.51167,1.57475) -- (-1.14412,1.57475);
\draw[postaction={decorate},red] (-0.51167,-1.57475) -- (-0.70711,-0.97325);
\draw[postaction={decorate},red] (-0.51167,-0.37175) -- (-0.70711,-0.97325);
\draw[postaction={decorate},red] (-0.51167,0.37175) -- (-0.70711,0.97325);
\draw[postaction={decorate},red] (-0.51167,1.57475) -- (-0.70711,0.97325);
\draw[postaction={decorate},red] (-0.51167,-1.57475) -- (0,-1.9465);
\draw[postaction={decorate},red] (-0.51167,-1.57475) -- (0,-1.203);
\draw[postaction={decorate},red] (0,0) -- (-0.51167,-0.37175);
\draw[postaction={decorate},red] (0,0) -- (-0.51167,0.37175);
\draw[postaction={decorate},red] (-0.51167,1.57475) -- (0,1.203);
\draw[postaction={decorate},red] (-0.51167,1.57475) -- (0,1.9465);
\draw[postaction={decorate},red] (0.19544,-0.6015) -- (0,-1.203);
\draw[postaction={decorate},red] (0,0) -- (0.19544,-0.6015);
\draw[postaction={decorate},red] (0,0) -- (0.19544,0.6015);
\draw[postaction={decorate},red] (0,0) -- (0.63246,0);
\draw[postaction={decorate},red] (0.19544,0.6015) -- (0,1.203);
\draw[postaction={decorate},red] (0.19544,-0.6015) -- (0.70711,-0.97325);
\draw[postaction={decorate},red] (0.19544,0.6015) -- (0.70711,0.97325);
\draw[postaction={decorate},red] (0.63246,0) -- (1.14412,-0.37175);
\draw[postaction={decorate},red] (0.63246,0) -- (1.14412,0.37175);
\draw[postaction={decorate},red] (1.33956,-0.97325) -- (0.70711,-0.97325);
\draw[postaction={decorate},red] (1.33956,0.97325) -- (0.70711,0.97325);
\draw[postaction={decorate},red] (1.33956,-0.97325) -- (1.14412,-1.57475);
\draw[postaction={decorate},red] (1.33956,-0.97325) -- (1.14412,-0.37175);
\draw[postaction={decorate},red] (1.33956,0.97325) -- (1.14412,0.37175);
\draw[postaction={decorate},red] (1.33956,0.97325) -- (1.14412,1.57475);
\draw[postaction={decorate},red] (1.33956,-0.97325) -- (1.85123,-0.6015);
\draw[postaction={decorate},red] (1.33956,0.97325) -- (1.85123,0.6015);

%% file: Fig3.tex
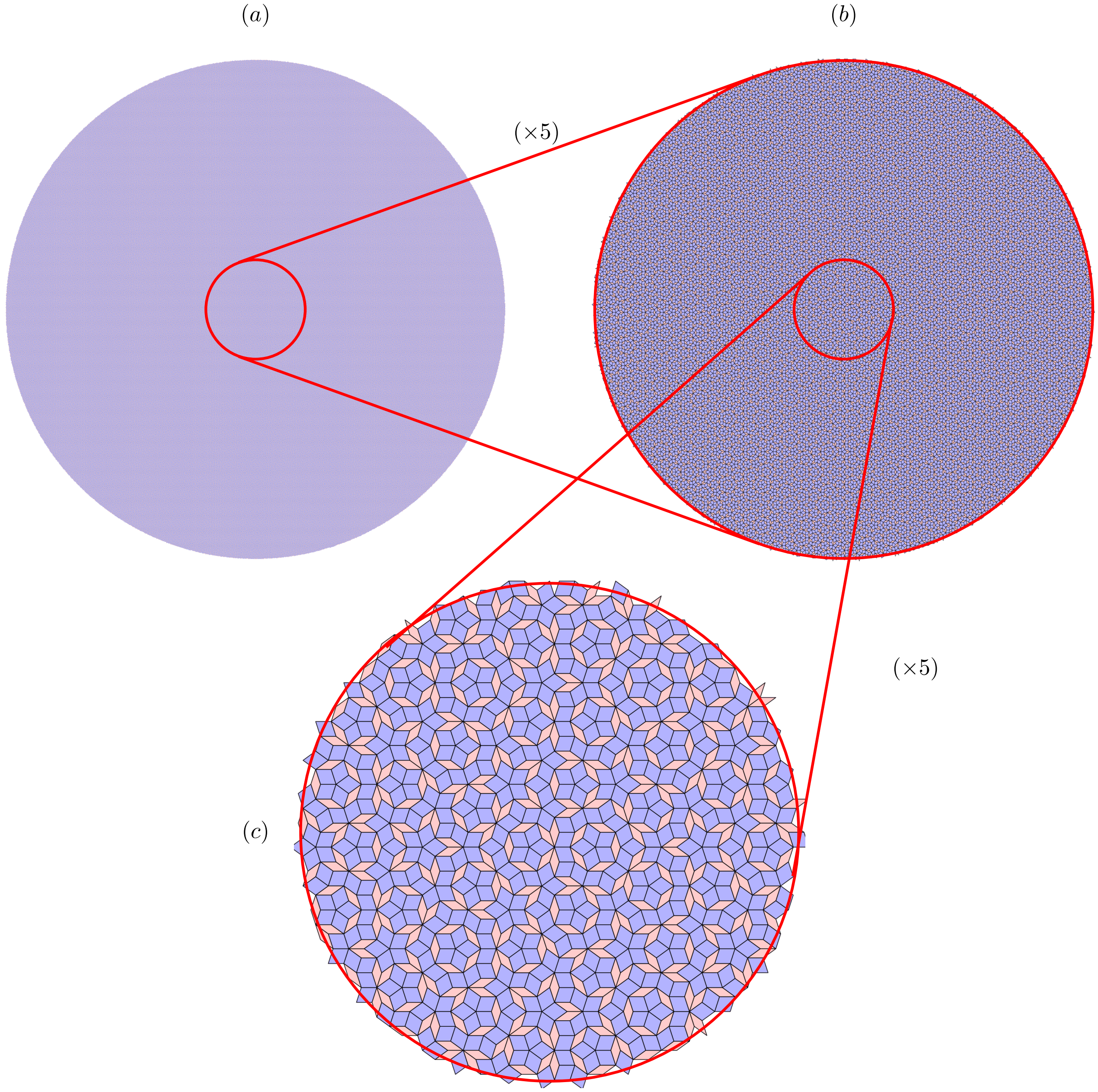
\begin{figure}[H]
\centering
\begin{tikzpicture}[scale=1]
    \node[anchor=south west, inner sep=0] (img1) at (0,8) {\includegraphics[width=0.46\textwidth]{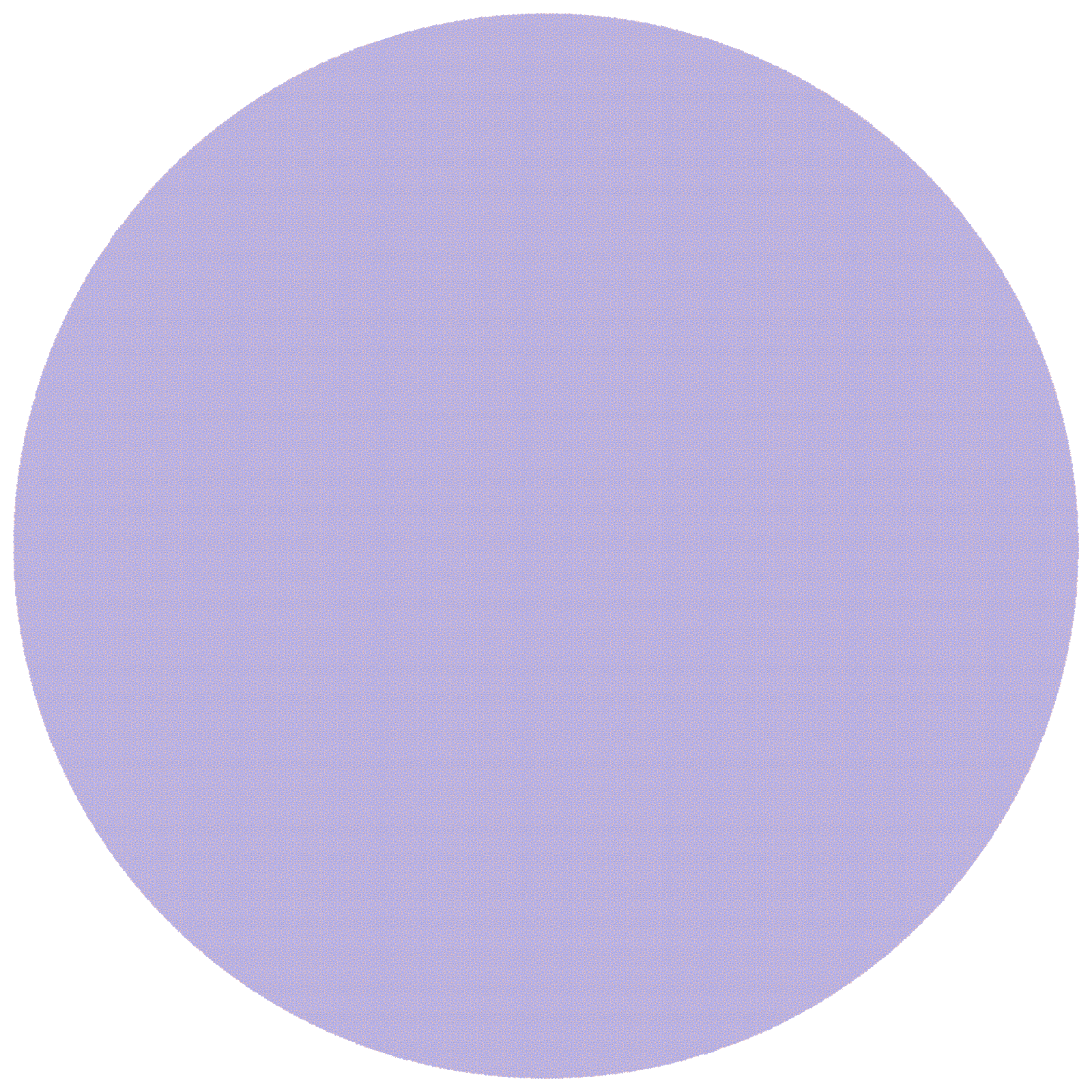}};
    \node[anchor=south west, inner sep=0] (img2) at (9,8) {\includegraphics[width=0.46\textwidth]{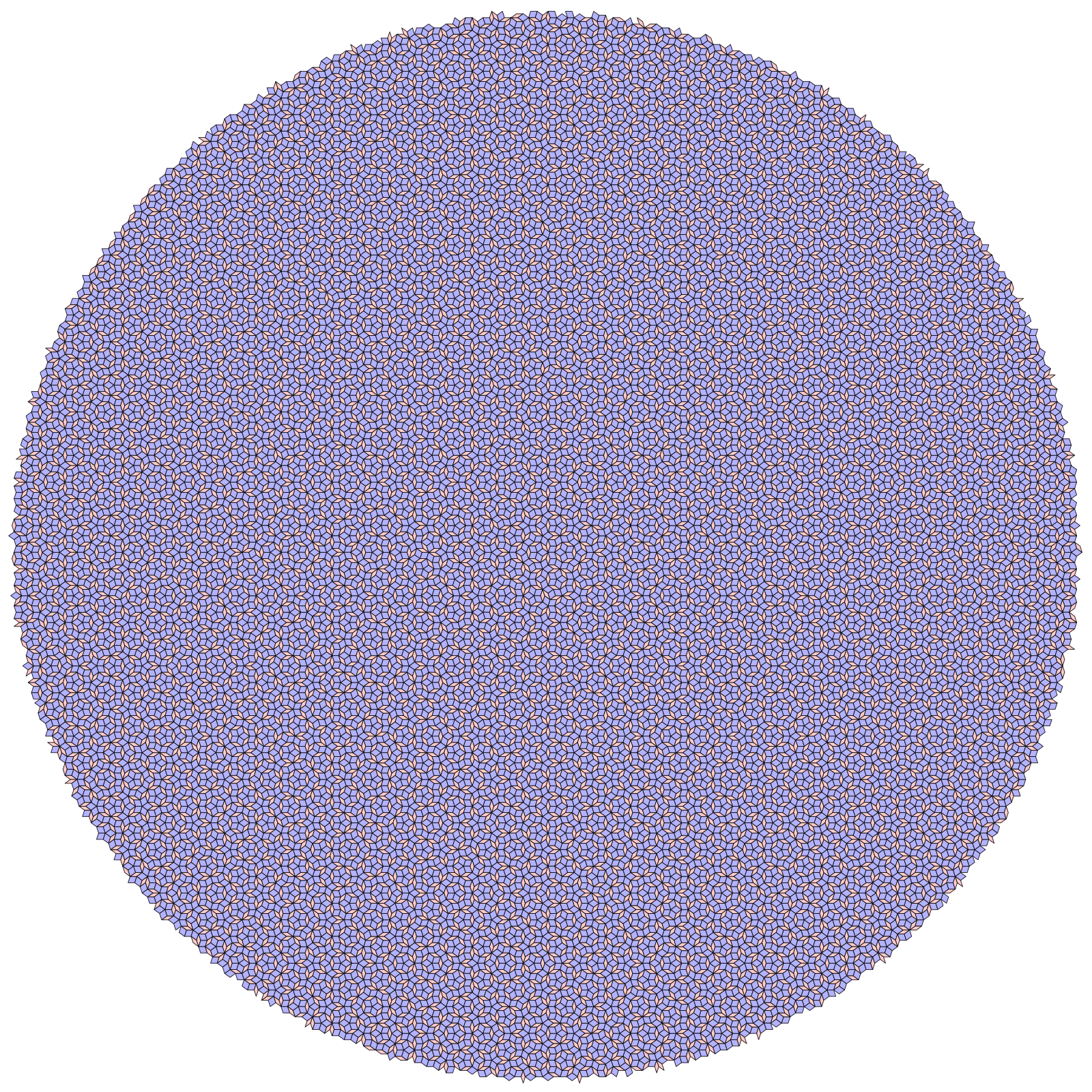}};
    \node[anchor=south west, inner sep=0] (img3) at (4.5,0) {\includegraphics[width=0.46\textwidth]{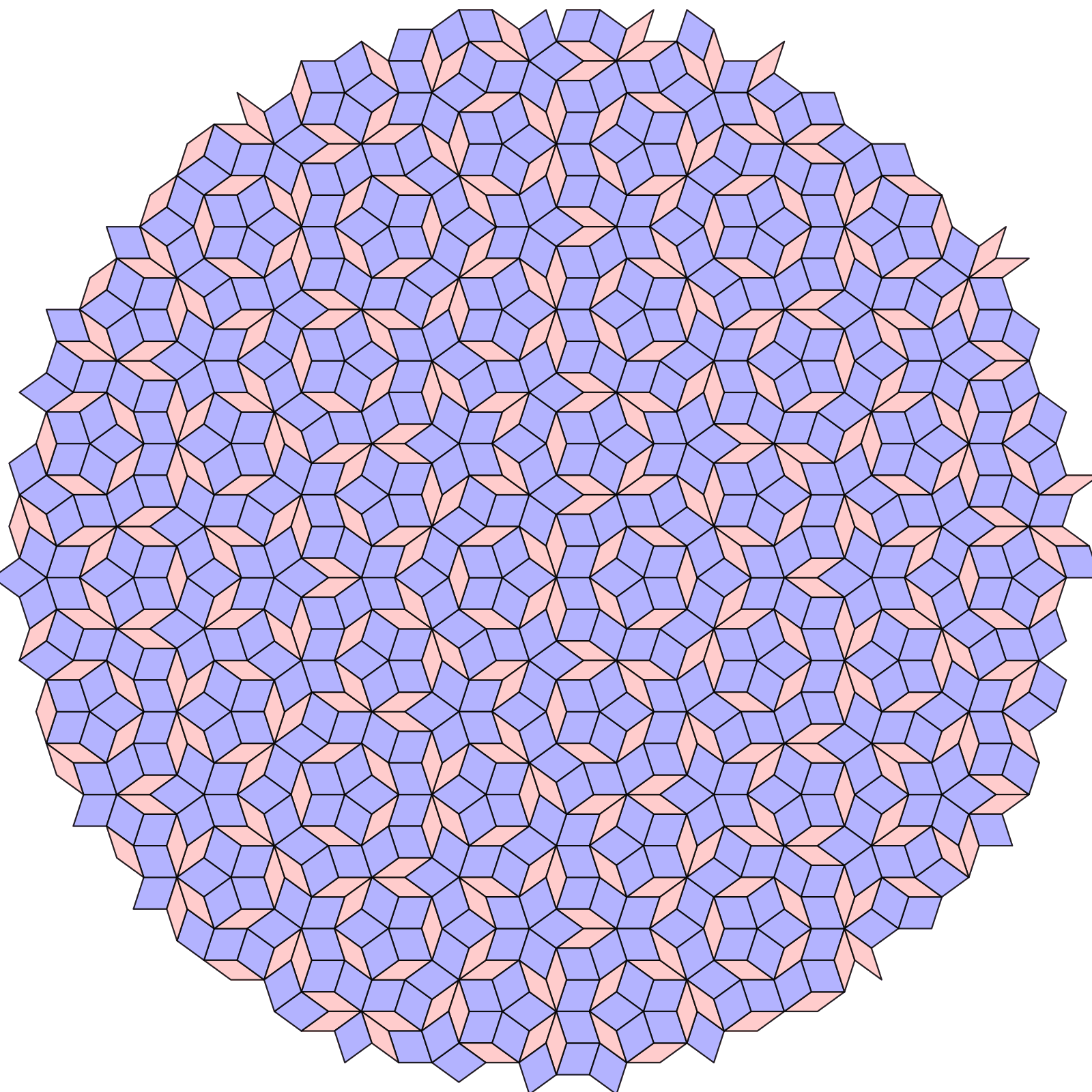}};
    \draw[red, very thick] (img1.center) circle (0.76cm);
    \draw[red, very thick] (img2.center) circle (3.81cm);
    \draw[red, very thick] (img2.center) circle (0.76cm);
    \draw[red, very thick] (img3.center) circle (3.81cm);
    \draw[red, very thick] ($(img1.center)+(-0.26cm,0.72cm)$) -- ($(img2.center) + (-1.29cm, 3.59cm)$);
    \draw[red, very thick] ($(img1.center)+(-0.26cm,-0.72cm)$) -- ($(img2.center) + (-1.29cm,-3.59cm)$);
    \draw[red, very thick] ($(img2.center)+(-0.50cm,0.57cm)$) -- ($(img3.center) + (-2.50cm, 2.83cm)$);
    \draw[red, very thick] ($(img2.center)+(0.74cm,-0.13cm)$) -- ($(img3.center) + (3.72cm,-0.67cm)$);
    \node at ($(img1.center)+(0,4.5cm)$) {$(a)$};
    \node at ($(img2.center)+(0,4.5cm)$) {$(b)$};
    \node at ($(img3.center)-(4.5cm,0)$) {$(c)$};
    \node at ($(img1.center)+(4.3cm,2.7cm)$) {$(\times 5)$};
    \node at ($(img3.center)+(5.6cm,2.5cm)$) {$(\times 5)$};
\end{tikzpicture}
\caption{Three different patches from the generic $(P_3)$ tiling (phason $(0.1234, 0.3141, 0.2718, 0.5772, -0.2865)$), all centered at the origin of the pentagrid : (a) a disk with radius $n=400a$ ($\simeq$ 619000 rhombi, $\simeq$ 621000 vertices), (b) a disk with radius $n=80a$ ($\simeq$ 25000 rhombi, $\simeq$ 25100 vertices) and (c) a disk with radius $n=16a$ (985 rhombi, 1052 vertices). Scale factor from (a) to (b) is $\times 5$, as well as from (b) to (c).}
\label{fig:generic}
\end{figure}

%% file: distribution.tex
\begin{figure}[H]
\centering
\begin{tikzpicture}
\begin{axis}[
    width=14cm, height=9cm,
    xlabel={Disk radius $R$ (in $a$ units)},
    ylabel={$\#$(thick rhombi)/$\#$(thin rhombi)},
    xmin=0, xmax=345,
    ymin=1.565,
    ymax=1.655,
    ytick={1.57,1.59,...,1.65},
    yticklabel style={/pgf/number format/precision=2},
    legend pos=south east,
    grid=major,
    grid style={gray!20},
]

\addplot[domain=0:345, samples=2, blue, dashed, thick, no marks]
    {1.6180};
\addlegendentry{golden ratio $\varphi$}

\addplot[
    only marks,
    mark=*,
    mark size=2pt,
    red,
    opacity=0.4,
] table [x=radius, y=ratio, col sep=comma] {ratio_raw.csv};
\addlegendentry{individual realizations}

\addplot[
    only marks,
    mark=*,
    mark size=1.5pt,
    black,
    thick,
] table [x=radius, y=mean_ratio, col sep=comma] {ratio_mean.csv};
\addlegendentry{mean over realizations}

\end{axis}
\end{tikzpicture}
\caption{
Uniformity of the distribution of thick and thin rhombi in a generic $P_3$ tiling; here we choose the phason $(0.1234, 0.3141, 0.2718, 0.5772, -0.2865)$. The values of the ratio $\#$(thick rhombi)/$\#$(thin rhombi) computed for 20 realizations (disks) with radius $R\in\{11a,22a,\ldots,332a\}$ and random center position, i.e. the same disks as in Figure~\ref{IndexStat} (in red) and their average value at fixed size (in black). The expected value, for all $P_3$ Penrose tilings as $R\rightarrow\infty$ is the golden ratio (thin, dashed blue line).}
\label{figure-distribution}
\end{figure}
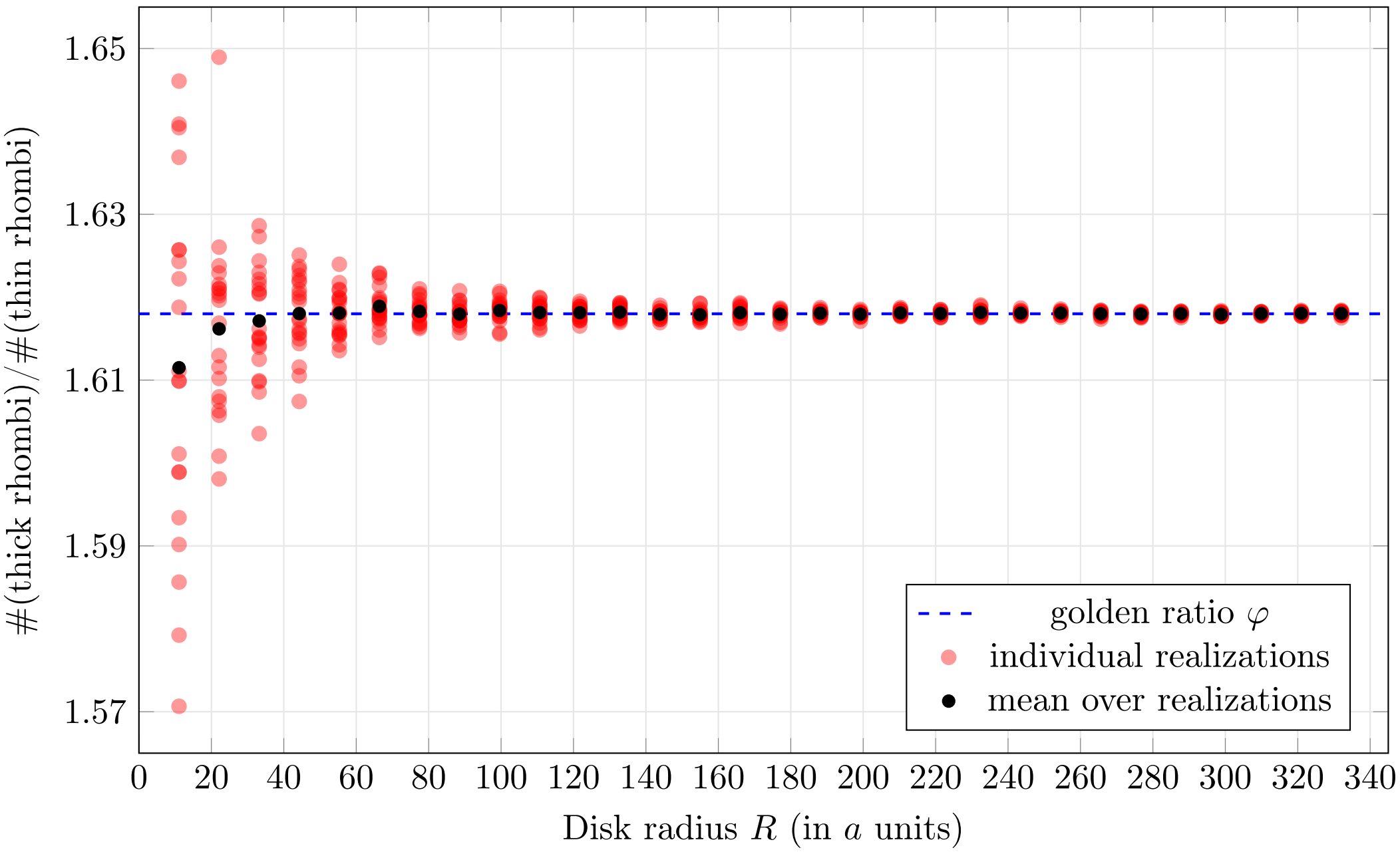

%% file: Energy.tex
\subsection{Elastic energy of a planar graph}

The crystallographic structure of real materials is essentially determined by particle interactions which in turn, depend strongly on inter-particle distance and particle charges. As far as the linear elastic behaviour is concerned, nonlinear interactions (short and/or long range) are usually approximated by constant stiffness(es) and quadratic in displacement expressions. In addition, modern molecular dynamics software include near-neighbour (NN) interactions, angular interactions, dihedral interactions (proper and improper) as well as torsion energy terms. They involve respectively, two-body, three-body and four-body interactions.

However, it is well-known \cite{ostoja2007} that in a different context, for macroscopic isotropic materials in two dimensions, the fully acceptable range of elastic constants defined by the positivity of the macroscopic energy is $E>0$ and $-1 < \nu < 1.$ For the regular triangular lattice this range can be completely covered by assuming only near-neighbor and angular interactions. In two-dimensions, the necessity to account for angular interactions is two-fold: a simple argument is that one cannot obtain two macroscopic independent values for $E$ and $\nu$ by using only one microscopic stiffness and the typical example is the regular triangular network for which, using only NN interactions, one obtains $\nu=1/3.$ In that case, including pure-angular interactions in which the elastic interaction energy is proportional to the square of the change in angles between two NN interactions extends the range of the Poisson coefficient to the whole interval $(-1,1)$ while using only the simplified Kirkwood--Keating approximation \cite{ostoja2007} will provide only $\nu\in(-\frac{1}{3},\frac{1}{3}).$ A second argument is that excepting the triangular lattice, all other regular planar lattices (square, hexagonal, rhombi, etc) are not stable when only NN interactions are accounted for. In this work we shall explore both alternatives, i.e. (a) NN and Kirkwood-Keating (angular) interactions and (b) NN and pure angular interactions.

\subsection{Near-neighbor interactions}
In the general case, as a planar tiling may contain segments with different lengths \cite{rieger2024}, the NN interaction energy between particles $i$ and $j$ -- located at respectively ${\bs X}^i\in{\mathbb R}^2$ and ${\bs X}^j\in{\mathbb R}^2$ -- can be written as
\begin{equation}
    W_{ij} = \frac{k_1}{8|{\bs r}_0^{ij}|^2}\left[{\bs r}^{ij}\cdot{\bs r}^{ij}-{\bs r}^{ij}_0\cdot{\bs r}^{ij}_0\right]^2 \simeq
    \frac{k_1}{2|{\bs r}_0^{ij}|^2}\left[({\bs u}^j-{\bs u}^i)\cdot{\bs r}^{ij}_0\right]^2 = \frac{k_1}{2}[({\bs u}^j-{\bs u}^i)\cdot {\bs N}^{ij}]^2,
    \label{NN}
\end{equation}
where we used
${\bs r}^{ij}_0 = {\bs X}^j-{\bs X}^i,$
${\bs r}^{ij} = {\bs x}^j-{\bs x}^i={\bs r}^{ij}_0 + {\bs u}^j-{\bs u}^i,$
${\bs N}^{ij} = {\bs r}_0^{ij}/|{\bs r}_0^{ij}|$
and the approximation holds when we neglect higher-order terms with respect to the displacement. As the final expression inherits from the reference configuration only the direction ${\bs N}^{ij},$ one can use different $k_1$ for different reference length NN interactions as otherwise, they do not represent the same material. This issue is not present in any of the Penrose tilings as, for any phason value, all Penrose tilings use the same thin and thick rhombi.

\subsection{Kirkwood-Keating angular (three-body) interactions}
The angular interaction energy in the Kirkwood\textcolor{red}{--}Keating approximation is a generalization of (\ref{NN}) so as to (partially) account for the change in the angle between directions defined by the NN pairs $(i,j)$ and $(i,k)$ so that we have
\begin{equation}
    W_{ijk} = \frac{k_2}{2|{\bs r}_0^{ij}||{\bs r}_0^{ik}|}\left[
     {\bs r}^{ij}\cdot{\bs r}^{ik}-{\bs r}^{ij}_0\cdot{\bs r}^{ik}_0\right]^2
     \simeq \frac{k_2}{2|{\bs r}_0^{ij}||{\bs r}_0^{ik}|}\left[
     ({\bs u}^j-{\bs u}^i)\cdot{\bs r}^{ik}_0{+}({\bs u}^k-{\bs u}^i)\cdot{\bs r}^{ij}_0\right]^2
    \label{AN}
\end{equation}
where we used notation introduced previously and once again, the approximation retain only the quadratic part with respect to displacements. This is a quite straightforward generalization of (\ref{NN}) as, when the three particles are aligned and the particle $i$ is located at the mid-point of the $(j,k)$ segment, then from (\ref{AN}) we recover (\ref{NN}). Moreover, in regular lattices or in quasi-periodic materials with a single characteristic length (as our situation) we can simplify (\ref{AN}) to obtain
\begin{equation}
    W_{ijk} = \frac{k_2}{2}[({\bs u}^j-{\bs u}^i)\cdot {\bs N}^{ik}+
                            ({\bs u}^k-{\bs u}^i)\cdot {\bs N}^{ij}]^2.
                            \label{AN2}
\end{equation}

\subsection{Pure angular (three-body) interactions}
The Kirkwood-Keating three-body elastic interaction energy (\ref{AN2}) captures the variations of angles between NN interactions and highlight a way to dissociate the values of the Young modulus and Poisson coefficient in the regular triangular lattice. However, in that case it fails\footnote{see Appendix A.} to cover the entire range for the values of the Poisson coefficient, i.e. the entire  interval $(-1,1).$ This observation indicates that some discrete energy is not accounted for and we point-out here that the three-body interaction (\ref{AN}) may vanish by the simultaneous variation of both the angle and the length of two NN interactions. Otherwise stated, in the model using NN and Kirkwood-Keating angular interactions, the two-body interactions and the three-body interactions are partially coupled. To solve this issue, the uncoupling can be realized for instance by choosing the angular energy as
\begin{equation}
W_{ijk} = \frac{k_2 a^2}{2}\left(\frac{\theta_{ijk}-\theta^0_{ijk}}{\theta^0_{ijk}}\right)^2,\quad
\theta_{ijk}=\arccos\left(\frac{{\bs r}^{ij}}{|{\bs r}^{ij}|}\cdot\frac{{\bs r}^{ik}}{|{\bs r}^{ik}|}\right),\quad
\theta^0_{ijk}=\arccos\left(\frac{{\bs r}^{ij}_0}{|{\bs r}^{ij}_0|}\cdot\frac{{\bs r}^{ik}_0}{|{\bs r}^{ik}_0|}\right)
\end{equation}
whose quadratic approximation, using $\delta\theta_{ijk}=-\delta(\cos\theta_{ijk})/\sin\theta^0_{ijk}$, is
\begin{equation}
W_{ijk} \simeq\frac{k_2}{2(\theta^0_{ijk}\sin\theta^0_{ijk})^2}\left[
(({\bs N}^{ij}\times{\bs N}^{ik})\times{\bs N}^{ij})\cdot({\bs u}^j-{\bs u}^i)+
(({\bs N}^{ik}\times{\bs N}^{ij})\times{\bs N}^{ik})\cdot({\bs u}^k-{\bs u}^i)\right]^2,
\end{equation}
which, by using the double cross-product formula, can be written as
\begin{equation}
W_{ijk} \simeq \frac{k_2}{2(\theta^0_{ijk}\sin\theta^0_{ijk})^2}[({\bs u}^j-{\bs u}^i)\cdot ({\mathbb P}^{ij}{\bs N}^{ik})+
                              ({\bs u}^k-{\bs u}^i)\cdot ({\mathbb P}^{ik}{\bs N}^{ij})]^2.
                            \label{AN3}
\end{equation}
Above we introduced ${\mathbb P}^{ab}={\mathbb I}-{\bs N}^{ab}\otimes{\bs N}^{ab}$ for the orthogonal projector to ${\bs N}^{ab}$ direction. Notice that formally, with respect to (\ref{AN2}) we introduced a scaling factor $1/(\theta^0_{ijk}\sin(\theta^0_{ijk}))^2$ and replaced the projection of the displacement ${\bs u}^j-{\bs u}^i$ to ${\bs N}^{ik}$ (in (\ref{AN2})) by the projection to the component of ${\bs N}^{ik}$ orthogonal to ${\bs N}^{ij}.$ From this perspective, (\ref{AN3}) does not generalize (\ref{NN}) as we need $\theta^0_{ijk}\neq 0,\pi$ (no flat angles).

\paragraph{Remark} Back to (\ref{AN2}), writing ${\bs N}^{ik} = {\mathbb P}^{ij}{\bs N}^{ik} + \cos\theta^0_{ijk}\,{\bs N}^{ij}$, where $\theta^0_{ijk}$ is the reference angle between ${\bs N}^{ij}$ and ${\bs N}^{ik}$ and ${\mathbb P}^{ij}$ the projector introduced above, (\ref{AN2}) becomes $W_{ijk} = \frac{k_2}{2}\big[a\,\delta(\cos\theta_{ijk}) + \cos\theta^0_{ijk}\,(\delta\ell_{ij}+\delta\ell_{ik})\big]^2$, where $\delta\ell_{ij}=({\bs u}^j-{\bs u}^i)\cdot{\bs N}^{ij}$ is the elongation of the edge $ij$ (already used for NN interactions): thus, the Kirkwood--Keating term couples the change of angle with the elongations of the two edges, the coupling being stronger at the $36^\circ$ and $144^\circ$ corners ($|\cos\theta^0_{ijk}|\simeq0.81$) than at the $72^\circ$ and $108^\circ$ ones ($|\cos\theta^0_{ijk}|\simeq0.31$).
Since $|{\mathbb P}^{ij}{\bs N}^{ik}|=\sin\theta^0_{ijk}$, (\ref{AN3}) reads $W_{ijk}\simeq\frac{k_2}{2(\theta^0_{ijk})^2}[({\bs u}^j-{\bs u}^i)\cdot{\bs T}^{ij}+({\bs u}^k-{\bs u}^i)\cdot{\bs T}^{ik}]^2$, where ${\bs T}^{ij}$ is the unit vector orthogonal to ${\bs N}^{ij}$ pointing towards ${\bs N}^{ik}$ (and ${\bs T}^{ik}$ likewise): each edge contributes only through its rotation so that, contrary to (\ref{AN2}), the energy does not depend on the edge elongations. Because of the factor $1/(\theta^0_{ijk})^2$, the effective angular stiffness $k_2a^2/(\theta^0_{ijk})^2$ depends on the reference angle: in the $P_3$ tilings it equals $2.53\,k_2a^2$ at the $36^\circ$ corners, $0.63\,k_2a^2$ at the $72^\circ$ ones, $0.28\,k_2a^2$ at the $108^\circ$ ones and $0.16\,k_2a^2$ at the $144^\circ$ ones, i.e. a ratio of 16 between the most acute and the most obtuse corners. Thus, while in the regular triangular network (Appendix A), where all corners are of $60^\circ$, the factor $1/(\theta^0)^2=9/\pi^2$ only rescales $k_2$, in the $P_3$ tilings it is not equivalent to a rescaling of $k_2$ in the energy $\frac{k_2a^2}{2}(\delta\theta_{ijk})^2$. This choice gives more weight to the acute corners of the thin rhombus and represents {\em the same material} following the analogy with different stiffnesses for different reference lengths\footnote{Recall that the stiffness of a continuum segment of length $l$ is $k=ES/l$; the relative change in angle is then $(\theta-\theta^0)/\theta^0$.}.

While a general comparison between the two models (\ref{NN}) - (\ref{AN2}) and (\ref{NN}) - (\ref{AN3}) is not possible in general, the frame of an aperiodic lattice leading to isotropic macroscopic behavior allow the comparison of the Poisson coefficient at identical Young modulus or vice-versa. For completeness, we present in an Appendix the relations between the microscopic stiffnesses $(k_1,k_2)$ and the macroscopic elastic moduli for models accounting for: (i) only (\ref{NN}), (ii) (\ref{NN}) and (\ref{AN2}) and (iii) (\ref{NN}) and (\ref{AN3}) in the particular case of the regular triangular network. 

\section{Macroscopic elasticity and anisotropy factor}

\subsection{Macroscopic elasticity for disordered media}
Endowing a planar graph with NN and angular elastic energies expressed either as (\ref{NN}) -- (\ref{AN2}) or (\ref{NN}) -- (\ref{AN3}) is the simplest discrete, mechanically stable structure and a minimal starting point to explore its macroscopic linear elastic properties. In our case, the total elastic energy of a finite, connected patch $\Omega$ from the Penrose tiling\footnote{Without loosing the generality, we consider here only patches that are unions of rhombi.} will contain all NN interactions and all angular interactions from the corners of the rhombi. Thus we assume that 

\begin{equation*}
    W(\Omega,u)=\sum_{i\in\Omega}\sum_{\substack{j\in \Omega,\ j<i,\\j\in\textrm{NN}(i)}} W_{ij}(u) +
     \sum_{i\in\Omega}\sum_{(j,k)\in{\cal C}(i)} W_{ijk}(u),
\end{equation*}
where the subscript $i$ runs over all graph vertices located in $\Omega,$ (so that the first term represents the elastic contribution of NN interactions) and ${\cal C}(i)$ is the set of the (unordered) pairs $(j,k)$ such that $ij$ and $ik$ are two consecutive edges of a same rhombus of $\Omega$, i.e. $\theta^0_{ijk}$ is a corner angle of a rhombus. A vertex with five neighbours, for instance, carries five angular terms (one per rhombus corner) and not ten (one per pair of neighbours).

Macroscopic elasticity of quasi-periodic and random materials can be defined as follows (see \cite{ostoja2007}): let $P$ be an arbitrary point in the lattice and consider a sequence of finite patches $\Omega_n$ obtained as the union of all rhombi from $\cal S$ whose centroid lies\footnote{There are alternative possibilities where one can account for all edges that have both vertices in $\Omega,$ which will contain incomplete rhombi. As all these choices lead to the same macroscopic behaviour we prefer the one that simplifies the implementation.} in $B(P,n)$ -- the disk of center $P$ and radius $n.$ Let ${\bs E}$ be an arbitrary symmetric matrix and let
\begin{equation}
    W_n(P) = \min_{u}\{W(\Omega_n,u), u={\bs E}x\ {\textrm on}\ \partial \Omega_n\}
    \label{min_N}
\end{equation}
the elastic energy of a boundary-value problem with a homogeneous Dirichlet boundary condition. Then, if
\begin{equation}
   \lim_{n\rightarrow\infty} \frac{1}{|\Omega_n|}W_n(P)
   \label{limit}
\end{equation}
exists and is independent of $P,$ we call it {\em the macroscopic elasticity} of the tiling skeleton endowed with previously described discrete interactions. 

We postpone the proof of the existence of the limit (homogenization theorem) to a future work and we focus here on the numerical investigation of the sequence $W_n(P)$ along various realizations for random $P$ in $\cal S$ and various patch sizes. Notice that, at fixed $P$ and fixed patch size $n$, each term of the sequence $W_n(P)$ is quadratic with respect to ${\bs E}$ so we can identify the fourth-order tensor ${\mathbb H}_n(P)$ such that
\begin{equation}
     \frac{1}{|\Omega_n|}W_n(P) = \frac{1}{2}{\mathbb H}_n(P)[{\bs E}]:{\bs E}.
\end{equation}
Thus, we are able to investigate numerically the behaviour of the sequence ${\mathbb H}_n(P).$ 

From its definition, the fourth-order tensor ${\mathbb H}_n(P)$ has all the symmetries of the Hooke tensor (the two minor and one major symmetry) but does not have any additional symmetry properties. By using a previously defined \cite{rieger2024} measure of anisotropy, we will show that numerical results obtained for various realization along a sequence of increasing size domains of a generic Penrose tiling from the $P_3$ class, strongly indicate that ${\mathbb H}_n(P)$ does not depend on $P$ and converges to an isotropic elastic behavior. This is already expected for the Sun and the Star tilings as, if the limit in (\ref{limit}) exists and is independent of $P$ then, it can be computed along the particular sequence of domains centered at the global high-symmetry point. From this perspective, as these two tilings have a five-fold rotational symmetry with respect to its symmetry center, group-theoretical results \cite{danescu1997} show that the expected macroscopic behavior is necessarily isotropic.
Our numerical results confirm that the macroscopic elastic behavior obtained along various realization in a generic tiling is the same for all $P_3$--class tilings and thus, can be computed along the particular sequence of domains centered at high symmetry points. As pointed above, along this sequence, the isotropy of the macroscopic response is granted by the five-fold symmetry around the origin.

As usual, implementation of the boundary condition in the quadratic minimization problem $(\ref{min_N})$ is performed by using Lagrange multipliers $\lambda_P\in{\mathbb R}^2$ for each boundary vertex $P\in\partial\Omega_n$ so instead of (\ref{min_N}), one can equivalently minimize
\begin{equation}
\hat{W}(\Omega_n,u,\lambda) =  W(\Omega_n,u)-\sum_{P\in\partial\Omega_n}\lambda_P\cdot({\bs E}x_P)
\end{equation}
where the Lagrange multiplier $\lambda_P$ represents the force acting on vertex $P\in\partial\Omega_n.$

We notice that the multipliers $\lambda_P$ are uniquely determined, and so is the macroscopic response, even though the discrete structure may have internal mobilities, i.e. interior displacements that cost no energy once the boundary displacements are imposed.
Indeed, when the structure is stable (the stiffness matrix is positive semi-definite), such a displacement field does not change the energy and, at equilibrium, does not change the forces acting on the boundary vertices.
A well-defined macroscopic response therefore does not require the interior of the domain to be rigid.
This point is addressed again in Section~\ref{sec:implementation}.

Moreover, from the Clapeyron theorem, at equilibrium we have
\begin{equation}
\min_{u}\{W(\Omega_n,u), u={\bs E}x\ {\textrm on}\ \partial \Omega_n\} = \frac{1}{2}\sum_{P\in\partial\Omega_n} \lambda_P\cdot ({\bs E}x_P)
\end{equation}
and, since ${\bs E}$ is constant, we obtain\footnote{This is exactly a discrete version of the Hill lemma.}
\begin{equation}
    \min_{u}\{W(\Omega_n,u), u={\bs E}x\ {\textrm on}\ \partial \Omega_n\} = \frac{1}{2}{\bs E} : \left(\sum_{P\in\partial\Omega_n} \lambda_P\otimes x_P\right).
    \label{clapeyron}
\end{equation}
We recognize the factor of ${\bs E}$ in the right-hand side above as the product between the macroscopic stress $\Sigma$ induced by the fixed macroscopic strain ${\bs E}$ and the area of $\Omega_n$. It follows that, by choosing successively ${\bs E}$ in the set {\scriptsize$\left\{ \left(\begin{array}{cc} 1 & 0\cr 0 & 0\end{array}\right),
\left(\begin{array}{cc} 0 & 0\cr 0 & 1\end{array}\right),
\frac{1}{2}\left(\begin{array}{cc} 0 & 1\cr 1 & 0\end{array}\right)
\right\}$} and computing the sum in the right-hand side of (\ref{clapeyron}) we obtain the three columns of the Hooke tensor (in the Voigt notation). Numerically, the boundary degrees of freedom are eliminated instead of using Lagrange multipliers: the boundary displacements ${\bs E}x_P$ are imposed, the equilibrium of the interior vertices is solved, and the forces $\lambda_P$ are recovered as the reactions at the boundary vertices.
This gives the same solution with a smaller, symmetric system.

%% file: Anisotropy.tex
In order to measure the distance from an arbitrary Hooke tensor to the subspace of isotropic Hooke tensors we recall here a concept introduced previously in \cite{rieger2024}. If $d$ is the space dimension, the fourth-order tensors that obey the two minor symmetries and the major symmetry of the Hooke tensor form a vector-space which has dimension $\frac{1}{8} d(d+1)(d^2+d+2).$ In two-dimensions, the natural scalar product induced by the classical index-contraction formula ${\mathbb A}::{\mathbb B} = A_{ijkl}B_{ijkl}$ is then
\begin{equation}
{\mathbb A}::{\mathbb B} = A_{11}B_{11} + A_{22}B_{22} + 2A_{12}B_{12}  +
4 (A_{16}B_{16} + A_{26}B_{26}+ A_{66}B_{66})
\label{scalar_product}
\end{equation}
where we used the Voigt notation
\begin{equation}
\begin{array}{lll}
  A_{1111}\rightarrow A_{11}, & A_{2222}\rightarrow A_{22}, & A_{1122}\rightarrow A_{12},\\[2pt]
 A_{1112}\rightarrow A_{16}, & A_{2212}\rightarrow A_{26}, & A_{1212}\rightarrow A_{66}.
\end{array}
\label{voigt}
\end{equation}

The vector subspace of isotropic Hooke tensors is spanned by linear combinations of the two fourth-order tensors (Voigt notation)
\begin{equation}
 {\mathbb H}_1 = \frac{1}{2}
 \begin{pmatrix}
 1 & 1 & 0\cr
 1 & 1 & 0\cr
 0 & 0 & 0
 \end{pmatrix} \quad \textrm{and}\quad
 {\mathbb H}_2 = \frac{1}{2\sqrt{2}}
 \begin{pmatrix*}[r]
 1 & -1 & 0\cr
-1 & 1 & 0\cr
 0 & 0 & 1
 \end{pmatrix*},
\end{equation}
which are normalized and orthogonal with respect to the scalar product defined in (\ref{scalar_product}). Thus, for any Hooke-type fourth-order tensor ${\mathbb H}$ we define
\begin{equation}
    {\mathbb H}^\perp = {\mathbb H} - ({\mathbb H}::{\mathbb H}_1){\mathbb H}_1 -
                ({\mathbb H}::{\mathbb H}_2){\mathbb H}_2
                \label{decomp}
\end{equation}
so that ${\mathbb H}^\perp$ is the component of ${\mathbb H}$ orthogonal to the 2-dimensional vector subspace of isotropic tensors. While formula (\ref{decomp}) holds for all fourth-order tensors that posses the minor and major symmetries of the Hooke tensor (which is a vector-space) only those located in the cone of positive definite\footnote{Recall that a fourth-order tensor with the two minor and one major symmetries ${\mathbb H}$ is positive-definite if for any ${\bs E}\neq{\bs O}$ we have $H_{ijkl}E_{ij}E_{kl}>0$.} tensors have a physical meaning. Thus, the function $I:\{{\mathbb H}, {\mathbb H}>0\}\rightarrow [0,1)$ defined through
\begin{equation}
    I({\mathbb H}) = \frac{||{\mathbb H}^\perp||}{||{\mathbb H}||} = ||\left({\mathbb H}/{||{\mathbb H}||}\right)^\perp||
\end{equation}
measures the amount of anisotropy carried by the direction of ${\mathbb H}.$ Here above, we used ${\mathbb H}>0$ to denote positivity of the Hooke tensor ${\mathbb H}$ with respect to the elastic energy. Notice that, as ${\mathbb H}^\perp$ depends linearly on ${\mathbb H}$ we have $I({\mathbb H})=I(\alpha{\mathbb H})$ for $\alpha\in{\mathbb R}^\star$ so that two parallel Hooke tensors carry the same anisotropy factor.

%% file: Implementation.tex
\subsection{Anisotropy index for random realizations on a generic tiling}

In order to explore the behavior of the sequence ${\mathbb H}_n(P)$ we start with a very large patch, further denoted ${\cal S}$, a disk of radius $400\simeq632a$ containing $\simeq1.55\times10^6$ rhombi. This is a $P_3$ Penrose tiling with phason $(0.1234, 0.3141, 0.2718, 0.5772, -0.2865)$, i.e. generic, obtained from the pentagrid construction with $a=\sqrt{2/5}\simeq0.632$. For each fixed radius $R_k = 7k$ and $1\leq k\leq 30$, we first select 20 random points $P_j\in{\cal S}$ uniformly distributed in the disk of radius $150$ centered at the origin (with a fixed seed of the random generator, so that the realizations can be reproduced) and, at fixed $j$ we define the domain $\Omega_k(P_j)$ as the collection of all rhombuses whose centroid lies in $B(P_j,R_k).$ This construction provide 20 random realizations at each fixed size. Identification of all boundary points is then reduced to the comparison of the sum of absolute values of all angles around each point in $\Omega_k(P_j)$ to $2\pi.$ For each fixed size, we first compute the associated ${\mathbb H}_k(P_j)$ for each realization $j$ and then its anisotropy factor $I({\mathbb H}_k(P_j)).$

It is known that analytical results for periodic media\footnote{see Appendix A} indicate that in the range $k_1 \simeq k_2$ one obtains materials with a negative Poisson ratio (i.e. auxetic) so, in order to avoid this particular macroscopic behaviour we choose to start our study with numerical values $(k_1,k_2)=(1, 0.1)$ for both models, i.e. (\ref{NN})-(\ref{AN2}) and (\ref{NN})-(\ref{AN3}).

\input{IsoIndexStat}

The obtained results are illustrated in Figure \ref{IndexStat} where the red dots indicate values of $I({\mathbb H}_n(P))$ for each realization while the black dots represent the set average of the anisotropy index over all realizations of the same size. A first remark is that $I({\mathbb H}_n(P))$ decreases from $\simeq 10^{-2}$ at $R\simeq11a$ to $\simeq6$--$7\times10^{-5}$ at $R\simeq332a$, for both angular models, with a dispersion with respect to $P$ of about one order of magnitude at each fixed size. Further, we notice a power-law decrease, $\langle I\rangle\propto R^{-3/2}$ approximately (a least-squares fit in log--log scale gives an exponent $-1.50$ for (\ref{NN})-(\ref{AN2}) and $-1.51$ for (\ref{NN})-(\ref{AN3})), of the anisotropy index with increasing size of the domain that strongly indicates, as expected, convergence toward the isotropic behavior.

\subsection{Random and centered realizations from Sun and Star configurations}

A common feature of all $P_3$ Penrose tilings is the asymptotic value of the ratio $\#(\textrm {thick rhombi})/\#(\textrm{thin rhombi})$ which, for any phason value, converge toward the golden ratio, $(1+\sqrt{5})/2.$ This indicate that, at identical physical properties, different tilings may be macroscopically equivalent. In fact, this property is necessary but not sufficient for the macroscopic equivalence of different tilings; the relevant property is that all $P_3$ tilings are locally indistinguishable. This means that any finite patch of one of them occurs, with the same frequency, in every other one so that, at identical physical properties, different $P_3$ tilings are expected to be macroscopically equivalent. 

In particular, the elastic properties can also be obtained on the Sun and Star tilings along any sequence of disks of increasing size. To confirm this, firstly we implement the computation on random position realizations of both Star and Sun tilings and compare the numerical results with those obtained previously. The limits obtained from these random realizations agree with those of the generic tiling within $10^{-5}$, and the average anisotropy index at $R\simeq332a$ is of the same order ($5.6$--$7.6\times10^{-5}$). Then, we also compute the macroscopic response along the particular sequence of domains centered at the high-symmetry point of the Sun and Star tilings and show that the obtained result, which is the limit of a sequence of isotropic Hooke tensors, is the same as that computed as an average on random realizations and moreover, the same as that obtained along a sequence of random realizations on a generic (non-singular) tiling.

Figure \ref{LambdaMu} illustrates both the Lamé constants $(\lambda_n,\mu_n)$ computed along the centered domains of the Star (in red) and Sun (in blue) tilings and the set-average values of $\lambda_n = \left< {\mathbb H}_n(P)\right>_{12}$ and $\mu_n = \left< {\mathbb H}_n(P)\right>_{66}$ obtained on random patches of the generic tiling (in black). We notice that, as expected, these three sequences are identical for large size domains (centered or not): for $R\gtrsim110a$ they differ by less than $2\times10^{-4}$.

The macroscopic limit is estimated as follows. Between two consecutive radii ($\Delta R\simeq11a$) the variation of $\lambda_n$ and $\mu_n$ falls below $10^{-4}$ for $R\gtrsim200a$, but this criterion alone underestimates the distance to the limit: the sequences behave as $X(R)\simeq X_\infty+c/R$, so that the variation between consecutive radii, $\simeq c\,\Delta R/R^2$, is much smaller than the remaining distance $c/R$ to the limit. We therefore fit $X(R)=X_\infty+c/R$ for $R\geq111a$ (dashed lines in Figure \ref{LambdaMu}); the fits on the generic, Star and Sun sequences agree within $7\times10^{-5}$ and give $(\lambda_\infty,\mu_\infty)\simeq(0.195,0.410)$ for (\ref{AN2}) and $(0.257,0.295)$ for (\ref{AN3}), i.e. $\nu\simeq0.19$ and $0.30$, respectively. The difference between the values at $R\simeq332a$ and these limits ($\leq10^{-3}$) gives the order of magnitude of the error.

\input{LambdaMu}

\subsection{Macroscopic constants as functions of microscopic interactions}

While positivity of both NN and angular interactions (i.e. $k_1>0$ and $k_2>0$) implies positivity of the macroscopic response (i.e., a positive definite Hooke tensor) the reciprocal is not true. In fact, it is well-known that the macroscopic energy may still be positive when $k_2$ is small but negative (see Appendix~A) or, as shown below, when $k_1$ is small but negative. 

Two different issues must be distinguished here.
A well-defined macroscopic response, i.e. a unique set of boundary forces $\lambda_P$ and a positive-definite Hooke tensor ${\mathbb H}_n$, does not require the discrete structure to be free of internal mobilities: a domain may have interior displacements of zero energy (floppy modes, see \cite{stenull2014}) that leave the boundary forces unchanged.
Conversely, the positivity of ${\mathbb H}_n$ does not guarantee the stability of the structure: a domain may have unstable internal modes (negative eigenvalues of the stiffness matrix of the interior vertices, $n_{\rm neg}>0$), for which the computed equilibrium is not an energy minimum although the tensor is positive-definite.
In the numerical implementation the boundary displacements are imposed and the interior equilibrium is solved by a symmetric factorization of the stiffness matrix of the interior vertices; the signs of its pivots give the number $n_{\rm neg}$ of unstable modes and the number $n_{\rm zero}$ of zero-energy modes (Sylvester's law of inertia).
A domain with internal mobilities ($n_{\rm zero}>0$) has a singular interior stiffness matrix: its boundary forces are still uniquely defined, but they are not computed by the direct solver used here, and such domains are flagged.

The Python scripts used to generate the tilings and to perform the computations on a computing cluster were developed with the assistance of Claude Opus (Anthropic).
Both conditions, positivity of ${\mathbb H}_n$ and $n_{\rm neg}=n_{\rm zero}=0$, are therefore checked.
For $(k_1,k_2)=(1,0.1)$ all the domains of Figures~\ref{IndexStat} and \ref{LambdaMu} satisfy $n_{\rm neg}=n_{\rm zero}=0$, for both angular models.
In the computations of Figure~\ref{YoungPoisson}, the domains with $n_{\rm neg}>0$ or $n_{\rm zero}>0$ are those of the black bands.

In order to explore this issue, we first notice that a scale change in the stiffnesses, i.e.  $(k_1,k_2)\rightarrow (\lambda k_1,\lambda k_2)$ induces the same scale change in the macroscopic response. This is a straightforward consequence of the linearity of the minimization problem, which is itself a consequence of the quadratic approximation of the discrete NN and angular energies. Thus, positivity of the macroscopic response is not affected by the scale change in $k_i$ so that, without loss of generality, we can put $(k_1,k_2)=(\cos\theta,\sin\theta)$ (notice that $k_1=\cos\theta<0$ for $\theta>90^\circ$) and study the positivity of the macroscopic response as a function of $\theta.$ We recall here that positivity of a Hooke tensor in two dimensions is equivalent to $\{\mu>0,\lambda+\mu>0\}$ or, equivalently, $\{E>0, -1<\nu <1\}.$

Figure \ref{YoungPoisson} shows the numerical values of the isotropic macroscopic response, i.e. $\{E(\theta),\nu(\theta)\}$ all of them computed on the largest domain, a disk of radius $R=210\simeq332a$ (i.e. $n=210$ in the units of the pentagrid construction) which contains $\simeq 426\,000$ rhombi and $\simeq 428\,000$ vertices, centered at the symmetry point of the Star tiling, for both angular models, by using a step of $\Delta\theta=3^\circ.$ At $\theta=0$, i.e. $k_2=0$ (central forces only), the centered disk of the Star tiling with clamped boundary has no zero-energy mode and no unstable mode ($n_{\rm zero}=n_{\rm neg}=0$, for both models since they coincide at $k_2=0$).
The computed response is $E\simeq0.004$ and $\nu\simeq0.996$, i.e. $\mu\simeq0.002\,\lambda$: the structure is stable, but its shear stiffness almost vanishes.
This is consistent with the degeneracy of the central-force moduli of Penrose networks reported in \cite{stenull2014}, for which generic patches carry internal mobilities.
As discussed above, such mobilities would not prevent the boundary forces, and hence the macroscopic response, from being well defined.

For the Kirkwood--Keating interactions (\ref{AN2}), classical materials with $\{E>0,\nu>0\}$ are obtained only for $\theta$ in two distinct but quite narrow intervals $\theta\in(0,\theta_0)\cup(\theta_1,\theta_2)$ (the gray bands in Figure \ref{YoungPoisson}), where $\theta_0\simeq11^\circ$, $\theta_1\simeq92^\circ$ and $\theta_2\simeq99^\circ$, the last computed stable value, the structure being unstable at $\theta=102^\circ$. In between these intervals the Poisson ratio is negative, with a minimum value $\nu\simeq-0.21$ at $\theta\simeq48^\circ$. For the pure angular interactions (\ref{AN3}) there is a single classical interval, $\theta\in(0,\theta_0')$ with $\theta_0'\simeq17^\circ$: the Poisson ratio is negative for $17^\circ\lesssim\theta\leq90^\circ$, decreases monotonically down to $\nu\simeq-0.33$ at $\theta=87^\circ$, and reaches $\nu=-1$ at $\theta=90^\circ$, where $k_1=0$ and the purely angular energy does not resist a uniform dilation ($\lambda+\mu=0$). For $\theta\geq93^\circ$ the structure is unstable.

At $\theta=90^\circ$ ($k_1=0$) the pure angular model (\ref{AN3}) loses positivity without losing stability.
A uniform dilation does not change the angles, so that it costs no energy: the macroscopic Hooke tensor is only positive semi-definite ($\lambda+\mu=0$, $\nu=-1$).
Since the boundary displacements are imposed, this dilation is not an internal mode, and the discrete structure remains stable ($n_{\rm neg}=n_{\rm zero}=0$).
In contrast, even when $k_1=0$, the Kirkwood--Keating angular energy partially accounts for the changes of NN lengths, and the Hooke tensor remains positive-definite.

\input{YoungPoisson}

%% file: IsoIndexStat.tex
\pgfplotstableread{
radius I_kk I_theta_rel
11.07 2.921e-02 2.264e-02
11.07 1.509e-02 1.186e-02
11.07 1.561e-02 1.215e-02
11.07 1.936e-02 1.376e-02
11.07 1.944e-02 1.278e-02
11.07 8.250e-03 6.213e-03
11.07 7.791e-03 4.935e-03
11.07 1.252e-02 8.872e-03
11.07 1.068e-02 8.826e-03
11.07 9.777e-03 8.196e-03
11.07 1.249e-02 9.817e-03
11.07 2.538e-02 1.710e-02
11.07 9.387e-03 6.746e-03
11.07 9.164e-03 7.579e-03
11.07 2.395e-02 1.527e-02
11.07 5.597e-03 4.441e-03
11.07 1.395e-02 1.014e-02
11.07 2.344e-02 1.844e-02
11.07 1.283e-02 1.016e-02
11.07 1.445e-02 1.195e-02
22.14 4.782e-03 3.212e-03
22.14 3.123e-03 2.972e-03
22.14 2.504e-03 1.406e-03
22.14 4.592e-03 2.965e-03
22.14 5.509e-03 4.239e-03
22.14 6.019e-03 5.404e-03
22.14 1.828e-03 1.841e-03
22.14 4.781e-03 3.563e-03
22.14 7.851e-03 4.780e-03
22.14 6.907e-03 5.827e-03
22.14 2.972e-03 2.567e-03
22.14 9.303e-03 6.150e-03
22.14 2.807e-03 2.754e-03
22.14 3.001e-03 1.339e-03
22.14 2.819e-03 3.452e-03
22.14 4.191e-03 3.965e-03
22.14 4.001e-03 3.264e-03
22.14 2.566e-03 1.253e-03
22.14 4.943e-03 4.121e-03
22.14 3.081e-03 1.498e-03
33.20 1.195e-03 5.854e-04
33.20 2.640e-03 1.651e-03
33.20 2.047e-03 1.180e-03
33.20 1.324e-03 9.440e-04
33.20 1.893e-03 1.889e-03
33.20 2.104e-03 1.512e-03
33.20 4.926e-04 3.526e-04
33.20 2.813e-03 2.553e-03
33.20 2.506e-03 2.228e-03
33.20 2.890e-03 2.353e-03
33.20 2.320e-03 1.780e-03
33.20 2.087e-03 1.399e-03
33.20 2.252e-03 1.611e-03
33.20 1.478e-03 1.030e-03
33.20 1.466e-03 1.351e-03
33.20 3.450e-03 2.953e-03
33.20 6.363e-04 3.532e-04
33.20 2.653e-03 1.925e-03
33.20 3.465e-03 2.815e-03
33.20 3.062e-03 2.571e-03
44.27 1.091e-03 8.047e-04
44.27 7.994e-04 6.563e-04
44.27 9.605e-04 5.890e-04
44.27 1.691e-03 1.117e-03
44.27 1.009e-03 7.052e-04
44.27 1.469e-03 1.170e-03
44.27 1.755e-03 1.001e-03
44.27 2.337e-03 1.542e-03
44.27 4.691e-04 6.295e-04
44.27 1.768e-03 1.155e-03
44.27 2.495e-04 7.777e-04
44.27 8.819e-04 1.044e-03
44.27 2.406e-03 1.769e-03
44.27 1.274e-03 1.171e-03
44.27 9.883e-04 7.272e-04
44.27 1.236e-03 1.081e-03
44.27 2.262e-03 1.386e-03
44.27 9.583e-04 8.816e-04
44.27 1.561e-03 1.103e-03
44.27 5.901e-04 7.127e-04
55.34 8.869e-04 8.553e-04
55.34 1.729e-03 1.157e-03
55.34 7.608e-04 7.905e-04
55.34 1.194e-03 1.029e-03
55.34 7.627e-04 6.092e-04
55.34 5.156e-04 6.068e-04
55.34 1.205e-03 1.002e-03
55.34 1.139e-03 7.941e-04
55.34 1.039e-03 9.153e-04
55.34 1.237e-03 6.955e-04
55.34 4.039e-04 4.117e-04
55.34 2.477e-04 3.007e-04
55.34 1.555e-03 1.361e-03
55.34 5.455e-04 4.875e-04
55.34 1.217e-03 1.081e-03
55.34 6.999e-04 5.527e-04
55.34 7.628e-04 5.327e-04
55.34 9.678e-04 5.852e-04
55.34 5.583e-04 3.778e-04
55.34 1.863e-03 1.388e-03
66.41 2.469e-04 3.209e-04
66.41 4.240e-04 5.000e-04
66.41 7.811e-04 4.462e-04
66.41 1.012e-03 6.643e-04
66.41 4.300e-04 1.982e-04
66.41 3.724e-04 3.320e-04
66.41 2.656e-04 4.937e-04
66.41 3.473e-04 3.337e-04
66.41 8.490e-04 6.093e-04
66.41 9.332e-04 7.184e-04
66.41 6.823e-04 5.296e-04
66.41 5.201e-04 3.767e-04
66.41 5.472e-04 2.980e-04
66.41 6.811e-04 4.166e-04
66.41 5.223e-04 2.853e-04
66.41 8.327e-04 4.450e-04
66.41 7.163e-04 5.614e-04
66.41 4.670e-04 4.855e-04
66.41 4.944e-04 3.355e-04
66.41 1.163e-03 7.991e-04
77.48 4.379e-04 3.025e-04
77.48 2.515e-04 2.122e-04
77.48 2.823e-04 2.563e-04
77.48 4.686e-04 3.808e-04
77.48 4.530e-04 4.314e-04
77.48 9.355e-04 6.340e-04
77.48 2.327e-04 1.728e-04
77.48 9.378e-04 4.610e-04
77.48 1.010e-03 5.765e-04
77.48 5.985e-04 5.425e-04
77.48 5.345e-04 5.094e-04
77.48 3.468e-04 3.058e-04
77.48 2.961e-04 2.293e-04
77.48 2.475e-04 1.674e-04
77.48 6.320e-04 6.062e-04
77.48 4.841e-04 4.696e-04
77.48 7.957e-04 6.406e-04
77.48 7.561e-04 6.095e-04
77.48 6.367e-04 4.320e-04
77.48 4.420e-04 3.134e-04
88.54 1.975e-04 1.455e-04
88.54 3.203e-04 2.649e-04
88.54 9.557e-04 6.447e-04
88.54 4.404e-04 3.721e-04
88.54 2.905e-04 2.452e-04
88.54 1.207e-04 1.483e-04
88.54 1.334e-03 1.031e-03
88.54 3.565e-04 3.554e-04
88.54 2.043e-04 1.488e-04
88.54 3.922e-04 2.783e-04
88.54 1.617e-04 1.985e-04
88.54 5.155e-04 3.507e-04
88.54 2.437e-04 1.899e-04
88.54 4.494e-04 3.588e-04
88.54 5.015e-04 2.925e-04
88.54 7.851e-04 5.306e-04
88.54 7.646e-04 5.145e-04
88.54 7.166e-04 4.893e-04
88.54 3.393e-04 2.624e-04
88.54 5.012e-04 3.286e-04
99.61 2.035e-04 2.356e-04
99.61 5.081e-04 4.702e-04
99.61 7.647e-05 1.030e-04
99.61 8.749e-04 6.076e-04
99.61 7.485e-04 5.655e-04
99.61 4.024e-04 2.394e-04
99.61 3.472e-04 3.512e-04
99.61 5.464e-04 4.261e-04
99.61 3.357e-04 1.876e-04
99.61 3.434e-04 2.000e-04
99.61 2.976e-04 3.340e-04
99.61 5.609e-04 4.086e-04
99.61 5.810e-04 4.706e-04
99.61 2.606e-04 2.965e-04
99.61 1.886e-04 1.702e-04
99.61 5.798e-04 4.172e-04
99.61 3.357e-04 3.100e-04
99.61 3.771e-04 2.445e-04
99.61 6.715e-04 5.514e-04
99.61 4.355e-04 4.176e-04
110.68 6.198e-04 4.290e-04
110.68 5.341e-04 3.481e-04
110.68 5.115e-05 1.204e-04
110.68 4.128e-04 4.407e-04
110.68 6.315e-04 4.785e-04
110.68 2.448e-04 2.195e-04
110.68 4.777e-04 3.718e-04
110.68 2.765e-04 2.142e-04
110.68 7.962e-04 5.874e-04
110.68 3.135e-04 2.637e-04
110.68 2.921e-04 2.206e-04
110.68 3.856e-04 2.978e-04
110.68 3.012e-04 2.829e-04
110.68 1.471e-04 1.106e-04
110.68 8.183e-04 6.322e-04
110.68 4.509e-04 2.663e-04
110.68 2.310e-04 1.387e-04
110.68 4.906e-04 3.699e-04
110.68 2.299e-04 1.359e-04
110.68 3.869e-04 3.020e-04
121.75 4.016e-04 3.974e-04
121.75 7.466e-05 9.538e-05
121.75 1.294e-04 1.131e-04
121.75 1.102e-04 9.462e-05
121.75 3.400e-04 2.365e-04
121.75 2.851e-04 2.523e-04
121.75 2.440e-04 1.925e-04
121.75 2.751e-04 1.298e-04
121.75 2.774e-04 2.016e-04
121.75 3.149e-04 2.317e-04
121.75 4.601e-04 3.150e-04
121.75 1.994e-04 1.398e-04
121.75 1.026e-04 7.847e-05
121.75 2.698e-04 2.538e-04
121.75 5.024e-04 3.697e-04
121.75 1.406e-04 1.405e-04
121.75 2.487e-04 2.318e-04
121.75 1.057e-04 5.875e-05
121.75 2.184e-04 1.866e-04
121.75 1.754e-04 1.299e-04
132.82 1.719e-04 1.262e-04
132.82 1.585e-04 1.145e-04
132.82 2.248e-04 2.125e-04
132.82 6.245e-05 9.140e-05
132.82 2.605e-04 2.214e-04
132.82 4.212e-04 2.910e-04
132.82 2.800e-04 1.761e-04
132.82 2.226e-04 1.745e-04
132.82 4.322e-04 3.170e-04
132.82 3.354e-04 1.636e-04
132.82 3.777e-04 2.601e-04
132.82 3.694e-04 3.177e-04
132.82 3.579e-04 1.941e-04
132.82 3.223e-04 2.880e-04
132.82 2.345e-04 1.780e-04
132.82 1.670e-04 1.276e-04
132.82 1.603e-04 1.374e-04
132.82 2.512e-04 1.541e-04
132.82 3.493e-04 2.911e-04
132.82 2.211e-04 1.924e-04
143.88 1.219e-04 7.409e-05
143.88 1.619e-04 1.256e-04
143.88 1.448e-04 1.470e-04
143.88 1.735e-04 1.030e-04
143.88 4.286e-04 2.936e-04
143.88 1.403e-04 1.240e-04
143.88 1.968e-04 1.438e-04
143.88 8.610e-05 7.523e-05
143.88 2.376e-04 2.201e-04
143.88 1.623e-04 9.445e-05
143.88 1.291e-04 1.084e-04
143.88 9.061e-05 1.068e-04
143.88 1.444e-04 1.498e-04
143.88 1.848e-04 1.765e-04
143.88 1.721e-04 1.504e-04
143.88 2.377e-04 1.837e-04
143.88 3.724e-04 2.121e-04
143.88 4.249e-04 3.639e-04
143.88 2.126e-04 1.486e-04
143.88 2.123e-04 1.342e-04
154.95 2.180e-05 4.162e-05
154.95 2.258e-04 1.742e-04
154.95 7.792e-05 5.709e-05
154.95 1.971e-04 1.170e-04
154.95 2.122e-04 1.235e-04
154.95 1.892e-04 1.877e-04
154.95 1.097e-04 9.562e-05
154.95 2.003e-04 1.432e-04
154.95 1.076e-04 8.068e-05
154.95 1.774e-04 1.532e-04
154.95 1.925e-04 1.454e-04
154.95 3.291e-04 2.317e-04
154.95 6.838e-05 6.050e-05
154.95 5.164e-05 7.740e-05
154.95 3.649e-04 2.380e-04
154.95 4.034e-04 2.928e-04
154.95 1.098e-04 9.291e-05
154.95 1.429e-04 1.038e-04
154.95 1.468e-04 1.338e-04
154.95 3.542e-04 2.177e-04
166.02 4.377e-04 3.043e-04
166.02 3.200e-04 2.326e-04
166.02 5.920e-05 1.487e-04
166.02 1.089e-04 8.189e-05
166.02 2.006e-04 1.615e-04
166.02 1.640e-04 8.158e-05
166.02 3.564e-04 2.774e-04
166.02 2.149e-04 1.396e-04
166.02 8.387e-05 1.075e-04
166.02 1.198e-04 1.196e-04
166.02 8.978e-05 8.901e-05
166.02 2.285e-04 1.882e-04
166.02 1.077e-04 1.028e-04
166.02 1.284e-04 9.190e-05
166.02 1.088e-04 6.632e-05
166.02 2.904e-04 2.350e-04
166.02 1.440e-04 1.076e-04
166.02 1.304e-05 3.590e-05
166.02 9.620e-05 1.003e-04
166.02 4.533e-05 7.372e-05
177.09 2.469e-04 1.565e-04
177.09 2.301e-04 1.756e-04
177.09 2.760e-04 1.846e-04
177.09 2.284e-04 2.024e-04
177.09 3.921e-04 2.851e-04
177.09 3.639e-04 2.886e-04
177.09 2.755e-04 2.433e-04
177.09 2.692e-04 1.911e-04
177.09 2.412e-04 1.735e-04
177.09 1.618e-04 1.109e-04
177.09 3.873e-04 2.958e-04
177.09 4.523e-05 7.916e-05
177.09 2.370e-04 2.092e-04
177.09 2.356e-04 1.594e-04
177.09 2.798e-04 2.077e-04
177.09 1.920e-04 1.265e-04
177.09 1.471e-04 1.240e-04
177.09 2.251e-04 1.791e-04
177.09 3.492e-05 3.372e-05
177.09 1.554e-04 1.379e-04
188.16 3.093e-04 2.524e-04
188.16 1.502e-04 8.236e-05
188.16 6.290e-05 5.316e-05
188.16 6.826e-05 7.134e-05
188.16 2.979e-04 1.990e-04
188.16 1.488e-04 1.128e-04
188.16 2.569e-04 1.850e-04
188.16 1.653e-04 1.059e-04
188.16 1.576e-04 1.464e-04
188.16 1.292e-04 8.834e-05
188.16 1.539e-04 1.454e-04
188.16 1.429e-04 1.448e-04
188.16 1.835e-04 1.463e-04
188.16 2.678e-04 1.936e-04
188.16 1.625e-04 1.152e-04
188.16 1.022e-04 8.999e-05
188.16 1.141e-04 1.315e-04
188.16 1.940e-04 1.703e-04
188.16 2.057e-04 1.595e-04
188.16 1.728e-04 1.035e-04
199.22 1.004e-04 1.033e-04
199.22 1.609e-04 1.125e-04
199.22 3.850e-04 2.895e-04
199.22 2.774e-04 2.141e-04
199.22 2.258e-04 1.819e-04
199.22 5.775e-05 7.826e-05
199.22 2.516e-04 1.845e-04
199.22 2.525e-04 1.580e-04
199.22 2.058e-04 1.794e-04
199.22 1.464e-04 1.324e-04
199.22 2.012e-04 1.867e-04
199.22 2.624e-04 2.095e-04
199.22 1.331e-04 9.405e-05
199.22 8.894e-05 9.643e-05
199.22 5.790e-05 6.771e-05
199.22 8.491e-05 5.959e-05
199.22 1.663e-04 1.536e-04
199.22 1.230e-04 9.985e-05
199.22 1.407e-04 1.173e-04
199.22 1.900e-04 1.492e-04
210.29 1.267e-04 8.232e-05
210.29 1.029e-04 5.201e-05
210.29 1.302e-04 1.086e-04
210.29 2.102e-04 1.664e-04
210.29 7.745e-05 4.867e-05
210.29 1.363e-04 8.083e-05
210.29 2.553e-05 2.195e-05
210.29 4.007e-05 3.081e-05
210.29 1.130e-04 8.412e-05
210.29 8.266e-05 7.381e-05
210.29 1.975e-04 1.612e-04
210.29 1.087e-04 1.147e-04
210.29 9.175e-05 7.739e-05
210.29 1.799e-04 1.183e-04
210.29 7.560e-05 5.672e-05
210.29 4.303e-05 3.255e-05
210.29 1.709e-04 8.464e-05
210.29 5.997e-05 5.728e-05
210.29 1.138e-04 9.361e-05
210.29 7.650e-05 4.477e-05
221.36 1.044e-04 7.364e-05
221.36 3.419e-04 2.371e-04
221.36 1.868e-04 1.381e-04
221.36 1.178e-04 8.155e-05
221.36 5.700e-05 6.447e-05
221.36 9.942e-05 6.765e-05
221.36 9.764e-05 6.281e-05
221.36 1.266e-04 8.621e-05
221.36 2.375e-05 3.507e-05
221.36 1.219e-04 9.287e-05
221.36 4.087e-05 4.333e-05
221.36 1.338e-04 8.498e-05
221.36 1.370e-04 8.283e-05
221.36 1.828e-04 1.455e-04
221.36 1.237e-04 8.437e-05
221.36 1.447e-04 9.768e-05
221.36 1.314e-04 9.631e-05
221.36 2.628e-05 4.422e-05
221.36 8.412e-05 5.809e-05
221.36 3.183e-04 2.419e-04
232.43 9.260e-05 4.813e-05
232.43 1.302e-04 9.358e-05
232.43 1.248e-04 8.092e-05
232.43 6.530e-05 2.693e-05
232.43 5.644e-05 6.501e-05
232.43 1.494e-04 7.105e-05
232.43 6.480e-05 5.211e-05
232.43 9.787e-05 8.324e-05
232.43 1.758e-04 1.168e-04
232.43 1.267e-04 9.380e-05
232.43 2.149e-04 1.506e-04
232.43 2.312e-04 1.195e-04
232.43 8.088e-05 4.983e-05
232.43 1.457e-04 9.754e-05
232.43 1.171e-04 8.347e-05
232.43 1.091e-04 8.789e-05
232.43 4.468e-05 6.903e-05
232.43 8.373e-05 5.150e-05
232.43 2.159e-04 1.075e-04
232.43 1.845e-04 1.361e-04
243.50 4.858e-05 4.940e-05
243.50 8.325e-05 4.571e-05
243.50 1.585e-04 1.434e-04
243.50 1.650e-04 1.513e-04
243.50 4.933e-05 4.713e-05
243.50 4.694e-05 4.182e-05
243.50 1.366e-04 9.935e-05
243.50 9.163e-05 7.753e-05
243.50 1.842e-04 1.515e-04
243.50 1.642e-04 1.240e-04
243.50 6.194e-05 4.977e-05
243.50 1.533e-04 1.277e-04
243.50 1.169e-04 1.059e-04
243.50 1.276e-04 9.922e-05
243.50 1.057e-04 7.586e-05
243.50 6.885e-05 5.872e-05
243.50 1.921e-04 1.506e-04
243.50 1.009e-04 8.295e-05
243.50 9.195e-05 8.787e-05
243.50 2.025e-04 1.517e-04
254.56 1.730e-04 1.230e-04
254.56 7.186e-05 6.543e-05
254.56 3.884e-05 5.178e-05
254.56 2.245e-04 1.327e-04
254.56 7.067e-05 5.353e-05
254.56 2.800e-05 5.434e-05
254.56 2.039e-05 3.308e-05
254.56 3.509e-05 5.654e-05
254.56 1.035e-04 6.160e-05
254.56 7.148e-05 8.256e-05
254.56 6.505e-05 7.425e-05
254.56 1.806e-04 1.147e-04
254.56 5.954e-05 4.820e-05
254.56 2.257e-04 1.697e-04
254.56 1.294e-04 9.399e-05
254.56 9.917e-05 6.102e-05
254.56 2.336e-04 1.613e-04
254.56 5.300e-05 4.199e-05
254.56 2.077e-04 1.675e-04
254.56 5.182e-05 5.394e-05
265.63 4.992e-05 6.556e-05
265.63 1.067e-04 8.911e-05
265.63 9.662e-05 5.859e-05
265.63 5.269e-05 4.883e-05
265.63 7.624e-05 7.647e-05
265.63 9.908e-05 7.034e-05
265.63 1.456e-04 1.226e-04
265.63 1.020e-04 8.442e-05
265.63 1.447e-05 3.454e-05
265.63 5.134e-05 4.457e-05
265.63 1.967e-04 1.642e-04
265.63 1.054e-04 1.018e-04
265.63 3.471e-05 3.143e-05
265.63 8.489e-05 4.763e-05
265.63 1.061e-04 7.599e-05
265.63 8.867e-05 7.932e-05
265.63 5.960e-05 6.719e-05
265.63 1.055e-04 7.476e-05
265.63 1.661e-04 1.430e-04
265.63 1.033e-04 8.792e-05
276.70 1.087e-04 7.645e-05
276.70 5.644e-05 4.474e-05
276.70 1.151e-04 9.845e-05
276.70 1.191e-04 8.649e-05
276.70 2.276e-04 1.534e-04
276.70 9.157e-05 7.861e-05
276.70 1.055e-04 7.851e-05
276.70 5.590e-05 3.448e-05
276.70 7.134e-05 4.940e-05
276.70 2.764e-05 3.646e-05
276.70 1.089e-04 8.805e-05
276.70 8.537e-05 3.963e-05
276.70 1.386e-04 9.629e-05
276.70 1.312e-04 8.545e-05
276.70 6.137e-05 4.388e-05
276.70 6.439e-05 5.960e-05
276.70 7.847e-05 5.204e-05
276.70 7.767e-05 4.514e-05
276.70 3.792e-05 1.699e-05
276.70 7.729e-05 7.208e-05
287.77 1.440e-04 9.482e-05
287.77 2.023e-05 2.791e-05
287.77 1.031e-04 9.074e-05
287.77 5.997e-05 4.176e-05
287.77 5.718e-05 4.162e-05
287.77 3.473e-05 2.909e-05
287.77 9.134e-05 6.990e-05
287.77 2.303e-05 1.883e-05
287.77 8.242e-05 5.157e-05
287.77 5.655e-05 3.160e-05
287.77 2.045e-04 1.396e-04
287.77 1.806e-05 3.556e-05
287.77 1.862e-04 1.578e-04
287.77 5.798e-05 5.077e-05
287.77 1.018e-04 7.041e-05
287.77 1.480e-04 1.224e-04
287.77 8.208e-05 6.579e-05
287.77 9.736e-05 6.796e-05
287.77 1.762e-04 1.315e-04
287.77 6.914e-05 6.138e-05
298.84 8.161e-05 5.914e-05
298.84 7.098e-05 5.863e-05
298.84 6.247e-05 4.479e-05
298.84 8.912e-05 5.460e-05
298.84 8.528e-05 3.472e-05
298.84 6.922e-05 5.532e-05
298.84 7.050e-05 4.702e-05
298.84 5.121e-05 2.678e-05
298.84 7.640e-05 6.807e-05
298.84 9.723e-05 8.623e-05
298.84 4.426e-05 2.489e-05
298.84 1.905e-05 2.593e-05
298.84 1.104e-04 6.675e-05
298.84 6.435e-05 5.640e-05
298.84 4.275e-05 2.609e-05
298.84 9.549e-05 7.975e-05
298.84 3.745e-05 2.019e-05
298.84 6.548e-05 4.405e-05
298.84 1.567e-04 1.131e-04
298.84 5.191e-05 3.922e-05
309.90 5.347e-05 3.851e-05
309.90 1.492e-04 1.173e-04
309.90 6.649e-05 6.613e-05
309.90 8.536e-05 6.846e-05
309.90 1.040e-04 7.586e-05
309.90 4.149e-05 3.371e-05
309.90 6.714e-05 3.527e-05
309.90 2.085e-05 1.502e-05
309.90 7.642e-05 5.184e-05
309.90 8.881e-05 5.888e-05
309.90 1.772e-04 1.492e-04
309.90 7.297e-05 6.397e-05
309.90 1.384e-04 9.203e-05
309.90 1.929e-05 2.760e-05
309.90 4.332e-05 1.940e-05
309.90 4.571e-05 3.282e-05
309.90 5.344e-05 3.398e-05
309.90 1.373e-05 9.983e-06
309.90 9.631e-05 4.242e-05
309.90 4.913e-05 2.730e-05
320.97 9.079e-05 7.419e-05
320.97 1.354e-04 1.046e-04
320.97 7.669e-05 5.209e-05
320.97 1.230e-04 8.603e-05
320.97 1.033e-04 8.181e-05
320.97 3.687e-05 4.486e-05
320.97 7.839e-05 5.572e-05
320.97 8.942e-05 6.500e-05
320.97 9.041e-05 6.492e-05
320.97 7.922e-05 7.552e-05
320.97 1.391e-04 1.039e-04
320.97 1.403e-04 1.010e-04
320.97 3.790e-05 2.624e-05
320.97 9.519e-05 6.265e-05
320.97 1.003e-04 7.561e-05
320.97 1.318e-04 9.643e-05
320.97 1.562e-04 1.102e-04
320.97 1.728e-04 1.205e-04
320.97 1.091e-04 8.046e-05
320.97 2.620e-05 3.650e-05
332.04 1.292e-04 9.047e-05
332.04 3.591e-05 3.316e-05
332.04 5.702e-05 3.311e-05
332.04 1.347e-04 9.093e-05
332.04 4.249e-05 5.766e-05
332.04 3.763e-05 2.288e-05
332.04 4.577e-05 4.209e-05
332.04 8.547e-05 9.072e-05
332.04 1.133e-04 8.982e-05
332.04 2.034e-05 1.563e-05
332.04 7.941e-05 5.278e-05
332.04 4.762e-05 3.559e-05
332.04 1.247e-04 8.640e-05
332.04 7.541e-05 5.584e-05
332.04 1.195e-05 3.119e-05
332.04 1.817e-04 1.259e-04
332.04 8.494e-05 7.257e-05
332.04 7.308e-05 5.472e-05
332.04 7.034e-05 6.320e-05
332.04 1.701e-05 1.525e-05
}\figVraw
\pgfplotstableread{
radius mean_kk mean_theta_rel
11.07 1.492e-02 1.109e-02
22.14 4.379e-03 3.329e-03
33.20 2.139e-03 1.652e-03
44.27 1.288e-03 1.001e-03
55.34 9.645e-04 7.766e-04
66.41 6.144e-04 4.575e-04
77.48 5.390e-04 4.127e-04
88.54 4.796e-04 3.575e-04
99.61 4.337e-04 3.503e-04
110.68 4.046e-04 3.115e-04
121.75 2.438e-04 1.925e-04
132.82 2.690e-04 2.014e-04
143.88 2.017e-04 1.568e-04
154.95 1.841e-04 1.384e-04
166.02 1.659e-04 1.373e-04
177.09 2.312e-04 1.782e-04
188.16 1.723e-04 1.348e-04
199.22 1.756e-04 1.434e-04
210.29 1.081e-04 7.953e-05
221.36 1.300e-04 9.593e-05
232.43 1.256e-04 8.422e-05
243.50 1.175e-04 9.607e-05
254.56 1.071e-04 8.505e-05
265.63 9.228e-05 7.841e-05
276.70 9.200e-05 6.681e-05
287.77 9.069e-05 7.005e-05
298.84 7.210e-05 5.159e-05
309.90 7.314e-05 5.298e-05
320.97 1.006e-04 7.591e-05
332.04 7.340e-05 5.799e-05
}\figVmean
\begin{figure}[ht!]
\centering
\begin{tikzpicture}
\begin{axis}[width=8.4cm, height=7.5cm, xmin=0, xmax=345, ymin=5e-6, ymax=0.05,
    ymode=log, grid=both, grid style={gray!20},
    xlabel={Disk radius $R$ (in $a$ units)},
    legend pos=north east, legend style={font=\footnotesize},
    title={(a) The model (\ref{NN})-(\ref{AN2})}, ylabel={$I({\mathbb H})$}, ylabel style={rotate=-90}]
\addplot[only marks, mark=*, mark size=1.2pt, red, opacity=0.5] table [x=radius, y=I_kk] {\figVraw};
\addlegendentry{$I({\mathbb H})$}
\addplot[black, mark=*, mark size=1.5pt] table [x=radius, y=mean_kk] {\figVmean};
\addlegendentry{$\langle I({\mathbb H})\rangle$}
\end{axis}
\end{tikzpicture}\hfill
\begin{tikzpicture}
\begin{axis}[width=8.4cm, height=7.5cm, xmin=0, xmax=345, ymin=5e-6, ymax=0.05,
    ymode=log, grid=both, grid style={gray!20},
    xlabel={Disk radius $R$ (in $a$ units)},
    legend pos=north east, legend style={font=\footnotesize},
    title={(b) The model (\ref{NN})-(\ref{AN3})}, yticklabels={}]
\addplot[only marks, mark=*, mark size=1.2pt, red, opacity=0.5] table [x=radius, y=I_theta_rel] {\figVraw};
\addlegendentry{$I({\mathbb H})$}
\addplot[black, mark=*, mark size=1.5pt] table [x=radius, y=mean_theta_rel] {\figVmean};
\addlegendentry{$\langle I({\mathbb H})\rangle$}
\end{axis}
\end{tikzpicture}

\vspace{2mm}
\begin{tikzpicture}
\begin{axis}[width=8.4cm, height=7.5cm, xmode=log, ymode=log, xmin=9, xmax=400, ymin=5e-6, ymax=0.05,
    grid=both, grid style={gray!20}, log basis x=10,
    xlabel={Disk radius $R$ (in $a$ units)},
    legend pos=south west, legend style={font=\footnotesize},
    title={(c) The model (\ref{NN})-(\ref{AN2}), log--log}, ylabel={$I({\mathbb H})$}, ylabel style={rotate=-90}]
\addplot[only marks, mark=*, mark size=1.2pt, red, opacity=0.5] table [x=radius, y=I_kk] {\figVraw};
\addlegendentry{$I({\mathbb H})$}
\addplot[black, mark=*, mark size=1.5pt] table [x=radius, y=mean_kk] {\figVmean};
\addlegendentry{$\langle I({\mathbb H})\rangle$}
\addplot[blue, dashed, thick, domain=9:400, samples=2] {4.2511e-01*x^(-1.504)};
\addlegendentry{$\propto R^{-1.50}$}
\end{axis}
\end{tikzpicture}\hfill
\begin{tikzpicture}
\begin{axis}[width=8.4cm, height=7.5cm, xmode=log, ymode=log, xmin=9, xmax=400, ymin=5e-6, ymax=0.05,
    grid=both, grid style={gray!20}, log basis x=10,
    xlabel={Disk radius $R$ (in $a$ units)},
    legend pos=south west, legend style={font=\footnotesize},
    title={(d) The model (\ref{NN})-(\ref{AN3}), log--log}, yticklabels={}]
\addplot[only marks, mark=*, mark size=1.2pt, red, opacity=0.5] table [x=radius, y=I_theta_rel] {\figVraw};
\addlegendentry{$I({\mathbb H})$}
\addplot[black, mark=*, mark size=1.5pt] table [x=radius, y=mean_theta_rel] {\figVmean};
\addlegendentry{$\langle I({\mathbb H})\rangle$}
\addplot[blue, dashed, thick, domain=9:400, samples=2] {3.2765e-01*x^(-1.505)};
\addlegendentry{$\propto R^{-1.51}$}
\end{axis}
\end{tikzpicture}
\caption{Evolution of the anisotropy index $I({\mathbb H})$ of 20 disks with random centers in the generic $(P_3)$ tiling (phason $(0.1234, 0.3141, 0.2718, 0.5772, -0.2865)$), in red, and of its average, in black, as functions of the disk radius, with $(k_1,k_2)=(1,0.1)$: (a) NN and Kirkwood--Keating angular interactions (\ref{NN})-(\ref{AN2}), (b) NN and pure angular interactions (\ref{NN})-(\ref{AN3}). In both cases the average index decreases from $\simeq10^{-2}$ ($R\simeq11a$) to $\simeq6$--$7\times10^{-5}$ ($R\simeq332a$). For the disks centered at the symmetry point of the Star and Sun tilings, $I({\mathbb H})<10^{-10}$ at all sizes as isotropy is granted by the five-fold symmetry. (c), (d): same data as in (a), (b) in log--log scale; the dashed blue line is the power law $\langle I({\mathbb H})\rangle\simeq C\,R^{p}$ fitted (least squares on $\log\langle I\rangle$) on the averages, with $p\simeq-1.50$ for (\ref{NN})-(\ref{AN2}) and $p\simeq-1.51$ for (\ref{NN})-(\ref{AN3}).}
\label{IndexStat}
\end{figure}
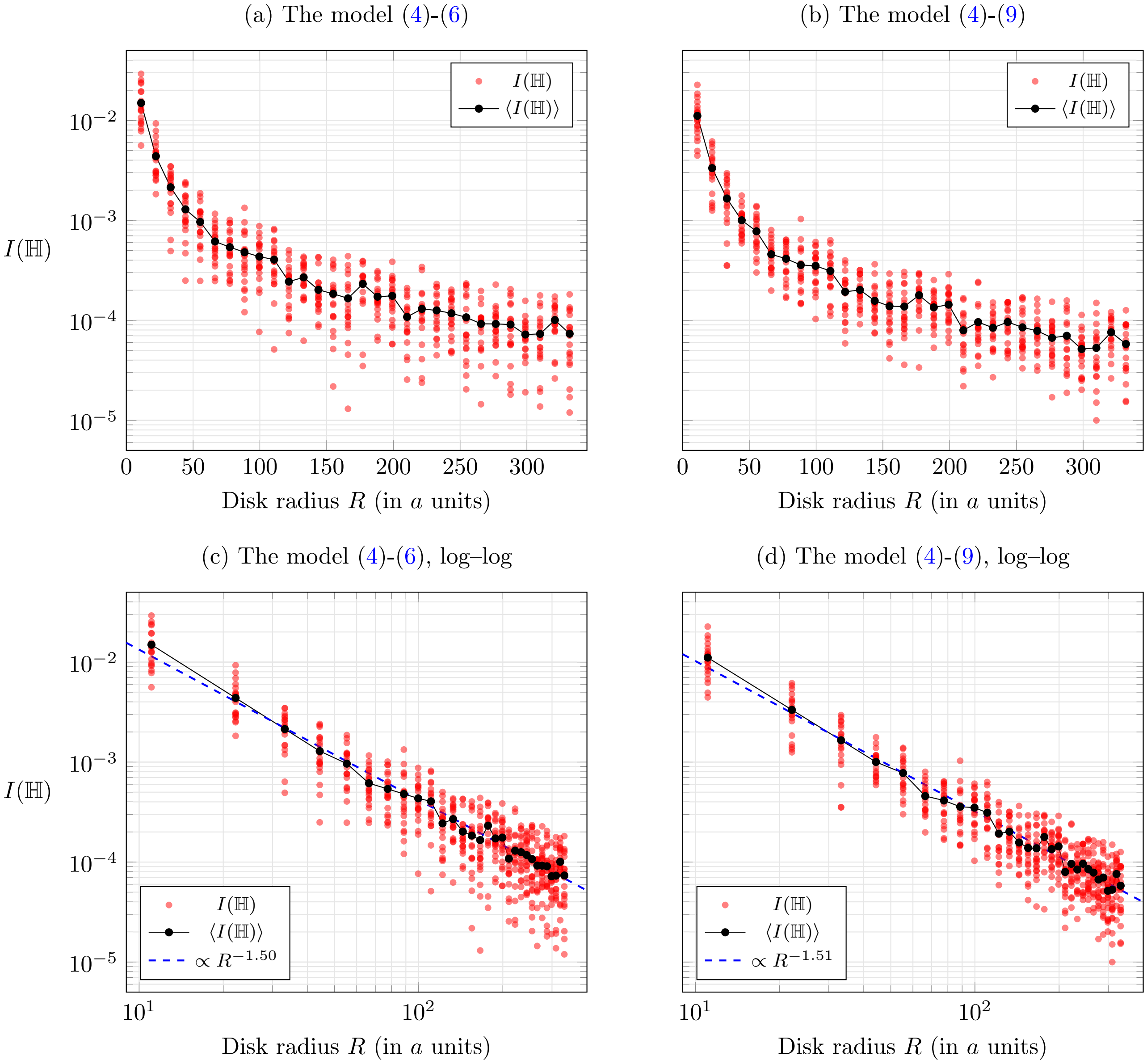

%% file: LambdaMu.tex
\pgfplotstableread{
radius lam_gen_kk mu_gen_kk lam_star_kk mu_star_kk lam_sun_kk mu_sun_kk lam_gen_theta_rel mu_gen_theta_rel lam_star_theta_rel mu_star_theta_rel lam_sun_theta_rel mu_sun_theta_rel
11.07 0.21343 0.43745 0.21340 0.43614 0.21980 0.44091 0.26738 0.32156 0.26661 0.32107 0.26991 0.32546
22.14 0.20405 0.42406 0.20191 0.42259 0.20395 0.42394 0.26217 0.30843 0.26147 0.30673 0.26246 0.30859
33.20 0.20103 0.41951 0.20113 0.41922 0.20109 0.41975 0.26057 0.30398 0.26071 0.30374 0.26044 0.30417
44.27 0.19941 0.41722 0.20036 0.41841 0.20000 0.41789 0.25970 0.30173 0.26007 0.30285 0.25992 0.30245
55.34 0.19848 0.41586 0.19832 0.41530 0.19852 0.41581 0.25919 0.30039 0.25929 0.29986 0.25894 0.30055
66.41 0.19781 0.41489 0.19849 0.41533 0.19742 0.41457 0.25888 0.29948 0.25920 0.29978 0.25881 0.29927
77.48 0.19749 0.41431 0.19705 0.41438 0.19776 0.41451 0.25868 0.29888 0.25842 0.29907 0.25888 0.29900
88.54 0.19719 0.41385 0.19723 0.41380 0.19790 0.41429 0.25850 0.29842 0.25840 0.29839 0.25865 0.29883
99.61 0.19685 0.41341 0.19734 0.41392 0.19710 0.41351 0.25832 0.29802 0.25846 0.29849 0.25842 0.29810
110.68 0.19671 0.41316 0.19676 0.41312 0.19679 0.41309 0.25826 0.29776 0.25825 0.29772 0.25826 0.29771
121.75 0.19653 0.41290 0.19644 0.41284 0.19669 0.41294 0.25815 0.29750 0.25818 0.29745 0.25821 0.29757
132.82 0.19638 0.41269 0.19626 0.41257 0.19622 0.41268 0.25807 0.29730 0.25800 0.29719 0.25800 0.29728
143.88 0.19630 0.41253 0.19646 0.41268 0.19633 0.41253 0.25802 0.29714 0.25802 0.29730 0.25802 0.29714
154.95 0.19619 0.41239 0.19635 0.41248 0.19626 0.41244 0.25797 0.29701 0.25799 0.29708 0.25803 0.29704
166.02 0.19611 0.41226 0.19614 0.41221 0.19620 0.41230 0.25792 0.29687 0.25791 0.29685 0.25797 0.29689
177.09 0.19604 0.41215 0.19592 0.41208 0.19604 0.41217 0.25789 0.29677 0.25787 0.29669 0.25788 0.29679
188.16 0.19595 0.41204 0.19601 0.41206 0.19602 0.41208 0.25784 0.29666 0.25787 0.29666 0.25782 0.29671
199.22 0.19591 0.41196 0.19590 0.41204 0.19602 0.41205 0.25782 0.29658 0.25783 0.29664 0.25786 0.29665
210.29 0.19584 0.41188 0.19599 0.41192 0.19585 0.41194 0.25778 0.29650 0.25781 0.29655 0.25777 0.29655
221.36 0.19580 0.41181 0.19580 0.41178 0.19583 0.41177 0.25775 0.29643 0.25778 0.29639 0.25778 0.29638
232.43 0.19575 0.41174 0.19578 0.41173 0.19570 0.41166 0.25773 0.29636 0.25777 0.29634 0.25772 0.29630
243.50 0.19572 0.41169 0.19572 0.41173 0.19570 0.41167 0.25771 0.29631 0.25770 0.29635 0.25771 0.29629
254.56 0.19568 0.41163 0.19570 0.41170 0.19566 0.41165 0.25769 0.29626 0.25769 0.29632 0.25768 0.29627
265.63 0.19565 0.41158 0.19556 0.41150 0.19562 0.41160 0.25767 0.29621 0.25763 0.29614 0.25764 0.29624
276.70 0.19562 0.41154 0.19562 0.41157 0.19567 0.41148 0.25766 0.29617 0.25765 0.29621 0.25767 0.29612
287.77 0.19559 0.41150 0.19553 0.41145 0.19559 0.41151 0.25764 0.29613 0.25763 0.29609 0.25765 0.29613
298.84 0.19557 0.41146 0.19558 0.41146 0.19556 0.41144 0.25763 0.29608 0.25764 0.29609 0.25763 0.29607
309.90 0.19554 0.41142 0.19550 0.41140 0.19547 0.41139 0.25762 0.29605 0.25762 0.29602 0.25760 0.29603
320.97 0.19552 0.41139 0.19547 0.41135 0.19550 0.41138 0.25761 0.29602 0.25759 0.29599 0.25760 0.29601
332.04 0.19549 0.41135 0.19549 0.41134 0.19543 0.41134 0.25759 0.29598 0.25761 0.29596 0.25758 0.29598
}\figVI
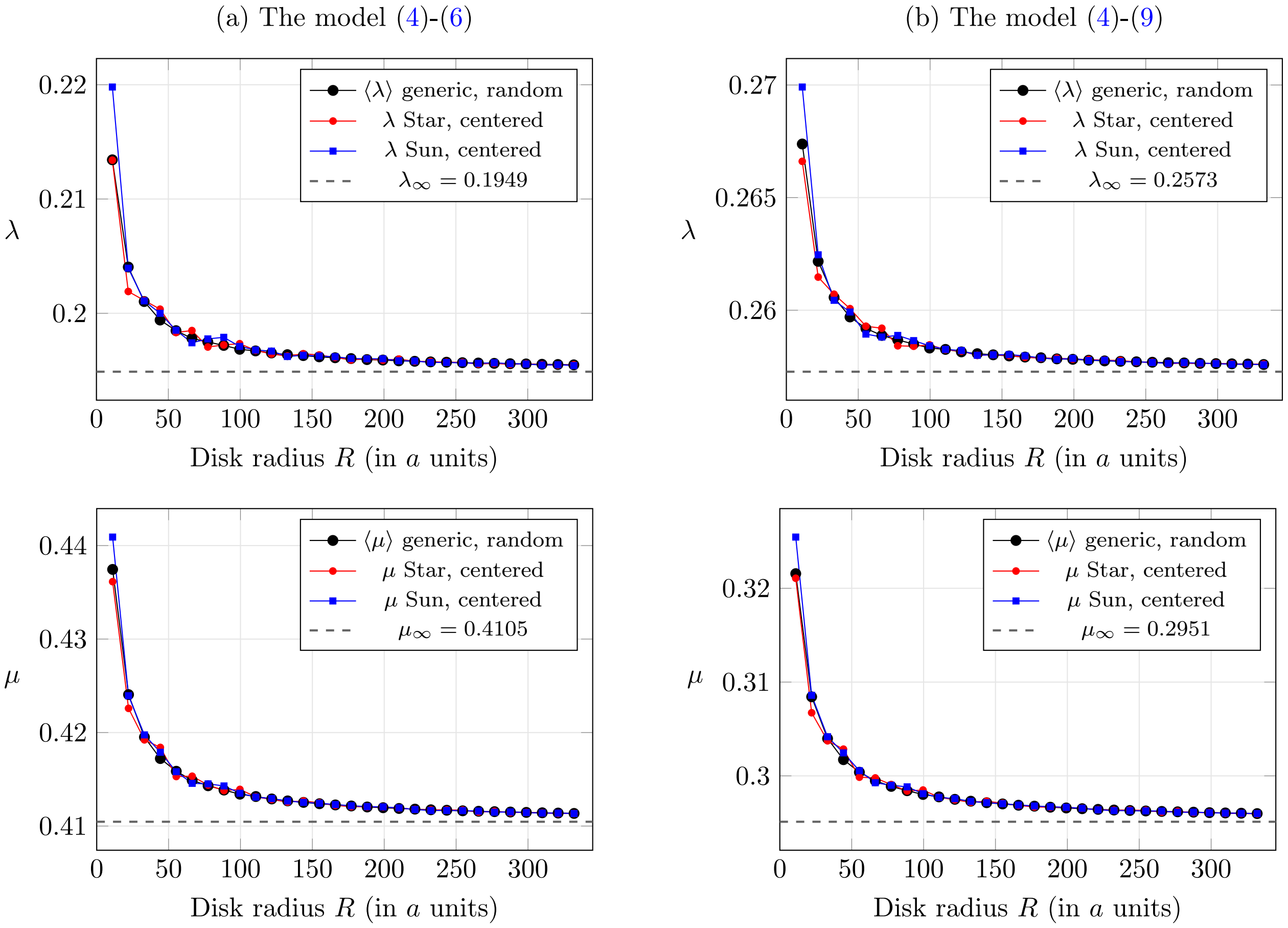
\begin{figure}[H]
\centering
\begin{minipage}{.48\textwidth}
\centering
\begin{tikzpicture}
\begin{axis}[width=8cm, height=6cm, xmin=0, xmax=345, grid=both, grid style={gray!20},
    scaled y ticks=false, y tick label style={/pgf/number format/.cd, fixed, precision=3},
    xlabel={Disk radius $R$ (in $a$ units)}, ylabel={$\lambda$}, ylabel style={rotate=-90},
    title={(a) The model (\ref{NN})-(\ref{AN2})}, legend pos=north east, legend style={font=\footnotesize}]
\addplot[black, mark=*, mark size=1.8pt] table [x=radius, y=lam_gen_kk] {\figVI};
\addlegendentry{$\langle\lambda\rangle$ generic, random}
\addplot[red, mark=*, mark size=1.2pt] table [x=radius, y=lam_star_kk] {\figVI};
\addlegendentry{$\lambda$ Star, centered}
\addplot[blue, mark=square*, mark size=1.1pt] table [x=radius, y=lam_sun_kk] {\figVI};
\addlegendentry{$\lambda$ Sun, centered}
\addplot[black!60, dashed, thick, domain=0:345, samples=2] {0.19489};
\addlegendentry{$\lambda_\infty=0.1949$}
\end{axis}
\end{tikzpicture}
\end{minipage}\hfill
\begin{minipage}{.48\textwidth}
\centering
\begin{tikzpicture}
\begin{axis}[width=8cm, height=6cm, xmin=0, xmax=345, grid=both, grid style={gray!20},
    scaled y ticks=false, y tick label style={/pgf/number format/.cd, fixed, precision=3},
    xlabel={Disk radius $R$ (in $a$ units)}, ylabel={$\lambda$}, ylabel style={rotate=-90},
    title={(b) The model (\ref{NN})-(\ref{AN3})}, legend pos=north east, legend style={font=\footnotesize}]
\addplot[black, mark=*, mark size=1.8pt] table [x=radius, y=lam_gen_theta_rel] {\figVI};
\addlegendentry{$\langle\lambda\rangle$ generic, random}
\addplot[red, mark=*, mark size=1.2pt] table [x=radius, y=lam_star_theta_rel] {\figVI};
\addlegendentry{$\lambda$ Star, centered}
\addplot[blue, mark=square*, mark size=1.1pt] table [x=radius, y=lam_sun_theta_rel] {\figVI};
\addlegendentry{$\lambda$ Sun, centered}
\addplot[black!60, dashed, thick, domain=0:345, samples=2] {0.25727};
\addlegendentry{$\lambda_\infty=0.2573$}
\end{axis}
\end{tikzpicture}
\end{minipage}

\vspace{3mm}
\begin{minipage}{.48\textwidth}
\centering
\begin{tikzpicture}
\begin{axis}[width=8cm, height=6cm, xmin=0, xmax=345, grid=both, grid style={gray!20},
    scaled y ticks=false, y tick label style={/pgf/number format/.cd, fixed, precision=3},
    xlabel={Disk radius $R$ (in $a$ units)}, ylabel={$\mu$}, ylabel style={rotate=-90},
    legend pos=north east, legend style={font=\footnotesize}]
\addplot[black, mark=*, mark size=1.8pt] table [x=radius, y=mu_gen_kk] {\figVI};
\addlegendentry{$\langle\mu\rangle$ generic, random}
\addplot[red, mark=*, mark size=1.2pt] table [x=radius, y=mu_star_kk] {\figVI};
\addlegendentry{$\mu$ Star, centered}
\addplot[blue, mark=square*, mark size=1.1pt] table [x=radius, y=mu_sun_kk] {\figVI};
\addlegendentry{$\mu$ Sun, centered}
\addplot[black!60, dashed, thick, domain=0:345, samples=2] {0.41046};
\addlegendentry{$\mu_\infty=0.4105$}
\end{axis}
\end{tikzpicture}
\end{minipage}\hfill
\begin{minipage}{.48\textwidth}
\centering
\begin{tikzpicture}
\begin{axis}[width=8cm, height=6cm, xmin=0, xmax=345, grid=both, grid style={gray!20},
    scaled y ticks=false, y tick label style={/pgf/number format/.cd, fixed, precision=3},
    xlabel={Disk radius $R$ (in $a$ units)}, ylabel={$\mu$}, ylabel style={rotate=-90},
    legend pos=north east, legend style={font=\footnotesize}]
\addplot[black, mark=*, mark size=1.8pt] table [x=radius, y=mu_gen_theta_rel] {\figVI};
\addlegendentry{$\langle\mu\rangle$ generic, random}
\addplot[red, mark=*, mark size=1.2pt] table [x=radius, y=mu_star_theta_rel] {\figVI};
\addlegendentry{$\mu$ Star, centered}
\addplot[blue, mark=square*, mark size=1.1pt] table [x=radius, y=mu_sun_theta_rel] {\figVI};
\addlegendentry{$\mu$ Sun, centered}
\addplot[black!60, dashed, thick, domain=0:345, samples=2] {0.29511};
\addlegendentry{$\mu_\infty=0.2951$}
\end{axis}
\end{tikzpicture}
\end{minipage}
\caption{Values of $\lambda = H_{12}$ (top) and $\mu = H_{66}$ (bottom) as functions of the disk radius, with $(k_1,k_2)=(1,0.1)$, for the Kirkwood--Keating angular interactions (\ref{NN})-(\ref{AN2}) (left) and the pure angular interactions (\ref{NN})-(\ref{AN3}) (right): set-average $\langle\cdot\rangle$ (at fixed size) over 20 disks with random centers in the generic $(P_3)$ tiling (in black), and single disks centered at the symmetry point of the Star (in red) and Sun (in blue) tilings. The dashed line is the limit $X_\infty$ obtained by fitting $X(R)=X_\infty+c/R$ to the set-averages for $R\geq111a$; the same fit on the Star and Sun sequences gives the same limits within $7\times10^{-5}$.}
\label{LambdaMu}
\end{figure}

%% file: YoungPoisson.tex
\pgfplotstableread{
theta nu_kk E_kk nu_theta_rel E_theta_rel
0 0.99586 0.00419 0.99586 0.00419
3 0.40358 0.67467 0.50104 0.54013
6 0.17625 1.00117 0.28784 0.78553
9 0.05474 1.22114 0.16475 0.92877
12 -0.02040 1.38991 0.08338 1.02046
15 -0.07089 1.52783 0.02498 1.08096
18 -0.10666 1.64421 -0.01935 1.12027
21 -0.13293 1.74397 -0.05441 1.14393
24 -0.15266 1.82990 -0.08305 1.15530
27 -0.16771 1.90373 -0.10705 1.15656
30 -0.17924 1.96655 -0.12758 1.14919
33 -0.18806 2.01910 -0.14548 1.13428
36 -0.19471 2.06188 -0.16131 1.11262
39 -0.19958 2.09522 -0.17551 1.08483
42 -0.20292 2.11939 -0.18841 1.05142
45 -0.20494 2.13454 -0.20026 1.01282
48 -0.20576 2.14083 -0.21125 0.96938
51 -0.20544 2.13833 -0.22154 0.92143
54 -0.20404 2.12712 -0.23127 0.86927
57 -0.20153 2.10724 -0.24055 0.81316
60 -0.19789 2.07870 -0.24947 0.75336
63 -0.19302 2.04150 -0.25813 0.69011
66 -0.18681 1.99561 -0.26659 0.62363
69 -0.17904 1.94093 -0.27495 0.55417
72 -0.16948 1.87735 -0.28329 0.48192
75 -0.15773 1.80463 -0.29171 0.40709
78 -0.14328 1.72243 -0.30033 0.32989
81 -0.12538 1.63023 -0.30939 0.25049
84 -0.10294 1.52719 -0.31937 0.16906
87 -0.07427 1.41197 -0.33237 0.08571
90 -0.03664 1.28233 -1.00000 0.00000
93 0.01491 1.13410 nan nan
96 0.09123 0.95783 nan nan
99 0.25056 0.70053 nan nan
102 nan nan nan nan
}\figVII
\begin{figure}[H]
\centering
\begin{tikzpicture}[trim axis left, trim axis right]
\begin{axis}[width=0.8\textwidth, height=0.4\textheight, axis y line*=left,
    xmin=-12, xmax=105, ymin=-1.12, ymax=1.05, grid=both, grid style={gray!20},
    xlabel={$\theta$ (degrees)}, ylabel={$\nu(\theta)$}, ylabel style={rotate=-90},
    legend style={at={(0.97,0.85)}, anchor=north east, font=\footnotesize},
    unbounded coords=jump]
\fill[gray!50] (axis cs:0.0,-1.06) rectangle (axis cs:11.2,-1.02);
\fill[gray!50] (axis cs:92.1,-1.06) rectangle (axis cs:99.0,-1.02);
\fill[black] (axis cs:100.5,-1.06) rectangle (axis cs:102.0,-1.02);
\node[anchor=east, font=\scriptsize] at (axis cs:-1,-1.040) {(\ref{AN2})};
\fill[gray!50] (axis cs:0.0,-1.11) rectangle (axis cs:16.7,-1.07);
\fill[black] (axis cs:91.5,-1.11) rectangle (axis cs:102.0,-1.07);
\node[anchor=east, font=\scriptsize] at (axis cs:-1,-1.090) {(\ref{AN3})};
\addplot[black, mark=*, mark size=1.6pt] table [x=theta, y=nu_kk] {\figVII};
\addlegendentry{$\nu$ (\ref{AN2})}
\addplot[black, mark=square, mark size=1.8pt] table [x=theta, y=nu_theta_rel] {\figVII};
\addlegendentry{$\nu$ (\ref{AN3})}
\end{axis}
\begin{axis}[width=0.8\textwidth, height=0.4\textheight, axis y line*=right, axis x line=none,
    xmin=-12, xmax=105, ymin=-0.2, ymax=2.2, ylabel={\color{red}$E(\theta)$}, ylabel style={rotate=-90},
    y tick label style={red}, legend style={at={(0.97,0.97)}, anchor=north east, font=\footnotesize},
    unbounded coords=jump]
\addplot[red, mark=*, mark size=1.6pt] table [x=theta, y=E_kk] {\figVII};
\addlegendentry{$E$ (\ref{AN2})}
\addplot[red, mark=square, mark size=1.8pt] table [x=theta, y=E_theta_rel] {\figVII};
\addlegendentry{$E$ (\ref{AN3})}
\end{axis}
\end{tikzpicture}
\caption{Values of the Young modulus $E(\theta)$ (in red, right axis) and of the Poisson coefficient $\nu(\theta)$ (in black, left axis) obtained using $(k_1,k_2) = (\cos\theta, \sin\theta)$ for $\theta\in[0^\circ,102^\circ]$, on the disk of radius $R\simeq332a$ centered at the symmetry point of the Star tiling, for the Kirkwood--Keating ((\ref{AN2}), full circles) and the pure angular ((\ref{AN3}), empty squares) interactions. The gray bands at the bottom show, for each model, the values of $\theta$ for which the material is classical ($\nu>0$); in between, the material is auxetic ($\nu<0$). The black bands show the values of $\theta$ for which the discrete structure is unstable, i.e. the stiffness matrix of the interior vertices (boundary clamped) has negative eigenvalues ($n_{\rm neg}>0$): $\theta=102^\circ$ for (\ref{AN2}) and $\theta\geq93^\circ$ for (\ref{AN3}), where this matrix is moreover singular ($n_{\rm zero}>0$); the corresponding values are not plotted (see Section~\ref{sec:implementation}). At $\theta=90^\circ$ ($k_1=0$) the structure is stable for both models; for (\ref{AN3}) the Hooke tensor is then only positive semi-definite ($\lambda+\mu=0$, $\nu=-1$). For $\theta>90^\circ$, $k_1=\cos\theta<0$.}
\label{YoungPoisson}
\end{figure}
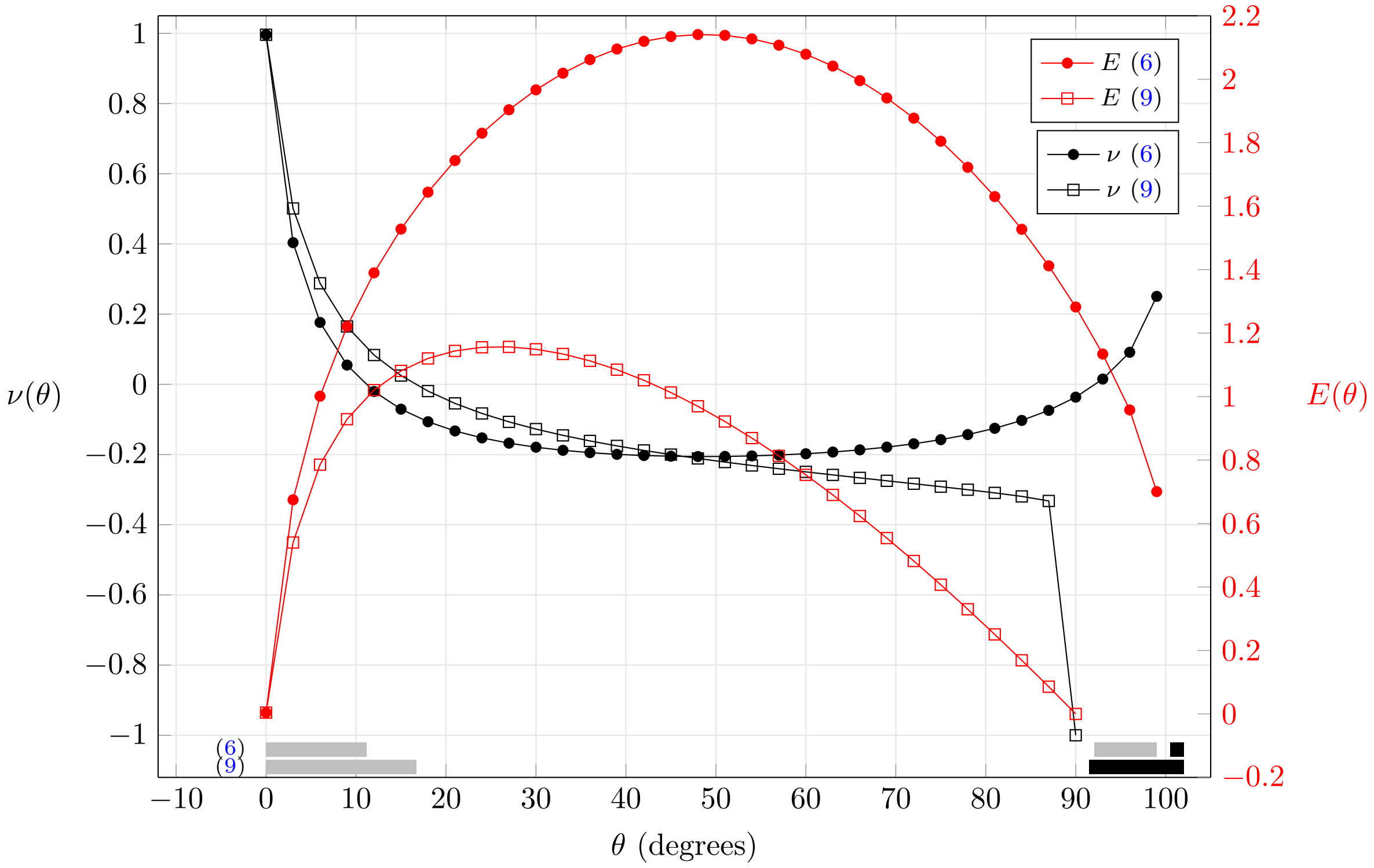

%% file: Conclusions.tex
We computed the macroscopic elasticity of the Penrose $P_3$ tiling skeleton with near-neighbour interactions and two angular interactions, Kirkwood--Keating and pure angular.
On random disks of a generic tiling, the anisotropy index decreases as $R^{-3/2}$, which indicates convergence toward an isotropic continuum.
The Lamé constants computed on disks centered at the symmetry point of the Sun and Star tilings, isotropic at every size, have the same limits as the set averages (within $7\times10^{-5}$); for $(k_1,k_2)=(1,0.1)$, $\nu\simeq0.19$ (Kirkwood--Keating) and $\nu\simeq0.30$ (pure angular).

Both models yield an auxetic response over a wide range of stiffness ratios, down to $\nu\simeq-0.21$ (Kirkwood--Keating) and $\nu\simeq-0.33$ (pure angular), the latter reaching $\nu=-1$ when $k_1=0$.
The stability of the discrete structure was checked independently of the positivity of the Hooke tensor; internal mobilities do not prevent a well-defined macroscopic response.

A general construction emerges from these results.
One starts from a periodic lattice in a higher-dimensional space, here $\mathbb{Z}^5\subset\mathbb{R}^5$, selects a direction of high symmetry, here $(1,1,1,1,1)$, and chooses as physical space a subspace normal to this direction, here a plane $E$.
The cut-and-project method then yields infinitely many tilings, parameterized by the phason.
Within a class of locally indistinguishable tilings, such as the $P_3$ class, all these tilings share the same macroscopic elastic properties.
Among them, a few configurations, here the Sun and the Star, possess a global symmetry inherited from the high-symmetry direction.
These particular configurations make the computation of the elastic constants simple, since the domains centered at the symmetry point provide a sequence of exactly symmetric responses.
Moreover, the symmetry of the direction is known in advance and imposes a severe restriction on the macroscopic Hooke tensor; in the present case, five-fold symmetry forces isotropy.

This construction is not specific to the Penrose tiling.
It suggests a systematic way to design aperiodic planar or spatial architectures whose macroscopic symmetry is prescribed by the choice of the high-dimensional lattice and of the projection direction.
The proof of the existence of the homogenized limit and the study of such other constructions are left for future work.

%% file: Appendix-A.tex
\appendix
\section{Young modulus and Poisson ratio in the regular triangular network}

For completeness, we recall here the exact values of the Young modulus and Poisson ratio obtained by using various discrete elastic interactions introduced in (\ref{NN}), (\ref{AN2}) and (\ref{AN3}). We skip the details of the formal computation and send the interested reader to \cite{ostoja2007}.

\begin{enumerate}
\item Using (\ref{NN}) only one obtains
\begin{equation}
C_{11}= \frac{3\sqrt{3}}{4} k_1, \qquad C_{12} = C_{66} = \frac{\sqrt{3}}{4} k_1,
\end{equation}
so that
\begin{equation}
    E(k_1)=\frac{2\sqrt{3}}{3} k_1 \qquad \nu = 1/3.
\end{equation}
Obviously $k_1>0$ insure $E>0,$ thus the positivity of the Hooke tensor.
\item Using (\ref{NN}) and (\ref{AN2}) (i.e. the Kirkwood-Keating approximation) for the angular elastic interactions one has
\begin{equation}
C_{11} = \frac{3\sqrt{3}}{4} (k_1 + 4 k_2), \qquad
C_{12} = \frac{\sqrt{3}}{4} (k_1 - 4 k_2), \qquad
C_{66} = \frac{\sqrt{3}}{4} (k_1 +8 k_2),
\end{equation}
so that
\begin{equation}
    E(k_1,k_2)=\frac{2(k_1+2k_2)(k_1+8k_2)}{\sqrt{3}(k_1+4k_2)} \qquad
    \nu(k_1,k_2) = \frac{k_1-4k_2}{3(k_1+4k_2)}.
\end{equation}
The three inequalities $E>0$ and $-1< \nu <1$ are fulfilled if $k_1>0$ and $k_2>0.$ With $(k_1,k_2)$ in the above range we get $\nu\in(-\frac{1}{3},\frac{1}{3})$ which is a partial enlargement on the range of the Poisson ratio.
\item Using (\ref{NN}) and (\ref{AN3}) for the angular elastic interactions we have
\begin{equation}
C_{11} = \frac{3\sqrt{3}}{4} (k_1 + 2 k_2), \qquad
C_{12} = \frac{\sqrt{3}}{4} (k_1 - 6 k_2), \qquad
C_{66} = \frac{\sqrt{3}}{4} (k_1 + 6 k_2),
\end{equation}
so that
\begin{equation}
    E(k_1,k_2)=\frac{2k_1(k_1 + 6k_2)}{\sqrt{3}(k_1 + 2k_2)} \qquad
    \nu(k_1,k_2) = \frac{k_1-6k_2}{3(k_1+2k_2)}.
    \end{equation}
This time the three inequalities $E>0$ and $-1<\nu <1$ are fulfilled if $k_1>0$ and $k_2> - k_1/6.$ As $k_1>0$ we put $k_2 = q k_1$ so that $q\in(-1/6,\infty);$ the Poisson ratio become $\nu(q) = \frac{1-6q}{3(1+2q)}$ and covers now the full range $(-1,1).$ 
\end{enumerate}

The macroscopic isotropic response allows a comparison between the two models. A both models contain equal contributions of NN interactions we introduce
\begin{equation}
    E_1(k_1,x) = \frac{2(k_1+2x)(k_1+8x)}{\sqrt{3}(k_1+4x)},\qquad
    E_2(k_1,y) = \frac{2k_1(k_1 + 6y)}{\sqrt{3}(k_1 + 2y)},
\end{equation}
and solve the equation $E_2(k_1,y)=E_1(k_1,x)$ (which is linear with respect to $y$) in order to obtain $y(k_1,x),$ a value that insure equal Young moduli for the two models. We obtain$y(k_1,x)=\frac{k_1\left(3E_1(k_1,x) - 2\sqrt{3}k_1\right)}{6\left(2\sqrt{3}k_1 - E_1(k_1,x)\right)}$ and subsequently, at equal Young moduli, $\nu_2(k_1,x) = \frac{k_1^2-8k_1k_2 - 32k_2^2}{3k_1(k_1+4k_2)},$ which gives finally
\begin{equation}
    \nu_1(k_1,k_2)-\nu_2(k_1,k_2) = \frac{4k_2(k_1+8k_2)}{3k_1(k1+4k_2)}.
\end{equation}
This shows that, for the regular triangular network, at equal Young modulus, the model (\ref{NN})-(\ref{AN2}) provide a Poisson coefficient larger than the model (\ref{NN})-(\ref{AN3}) when both $k_1>0$ and $k_2>0.$ Only for $k_2\in(-1/8,0)$ (which is not a value acceptable for the model (\ref{NN})-(\ref{AN2})) the Poisson coefficient for the model (\ref{NN})-(\ref{AN3}) is larger than $1/3,$ a domain not covered by the model (\ref{NN})-(\ref{AN2}).

We notice here that the above comparison is valid only for the regular triangular network (in which case the computation is explicit) but does not hold for the Penrose tilings or other complex planar networks.